# Superposition Naturally Generates Heliospheric Pickup Ion Velocity Distributions

G. Livadiotis, D.J. McComas

Department of Astrophysical Sciences, Princeton University, Princeton, NJ 08544, USA; glivadiotis@princeton.edu

## Abstract

This study introduces and examines a critical early stage in the evolution of pickup ions (PUIs): the superposition of newly formed ring distributions arising from natural fluctuations in the local magnetic field. Traditional descriptions consider PUI ring formation in a steady, mean magnetic field, followed by pitch-angle scattering and polytropic cooling. However, such prior models face key limitations, including insufficient isotropization under weak turbulence, sensitivity to magnetic-field orientation, and sensitive responses to varying solar wind conditions. Here we overcome these limitations by formulating a superposition of ring distributions over the angular distribution of fluctuating magnetic field directions. For this, we derive the analytic expressions for ring distributions under arbitrary field orientations and construct the angular distribution by integrating magnetic fluctuations over magnitude. This distribution is stationary and follows the kappa statistics, consistent with generalized central limit behavior in turbulent, correlated systems. The resulting “superposed-ring distributions” are continuously formed on timescales much shorter than pitch-angle diffusion and are relatively insensitive to the mean-field direction. Integration along solar-wind flow from near the Sun to 1 au demonstrates that pitch-angle scattering becomes less effective for broader fluctuations, leaving superposition the dominant mechanism. Finally, we provide the five evolutionary PUI phases: (i) pickup and ring formation, (ii) rapid ring superposition on the turbulence timescale, (iii) pitch-angle scattering, (iv) polytropic cooling, and (v) long-term thermalization. This development closes a critical gap in PUI theory by capturing the immediate impact of magnetic-field intermittency on PUI distribution formation, complementing existing theories of isotropization and turbulence evolution.

## 1. Introduction

Pickup ions (PUIs) in the heliosphere originate from interstellar neutral atoms that cross the heliopause and propagate freely through the heliosheath and solar wind plasmas until they become ionized. Neutral hydrogen atoms from the local interstellar medium enter the heliosphere with a bulk speed of about 20–25 km/s relative to the Sun and are gradually depleted through ionization processes, primarily charge exchange with solar wind protons, as well as photoionization and electron impact ionization (W.I. Axford 1972; H.J. Fahr 1973; E. Möbius et al. 1985). Once ionized, these particles are instantaneously subjected to the solar wind’s convective electric field, $\vec{E} = -\vec{V}_{\mathrm{sw}} \times \vec{B}$, and begin to respond as charged particles in a magnetized flow (e.g., V.M. Vasyliūnas & G.L. Siscoe 1976). Because their initial speed is much smaller than the solar wind speed, newly created PUI protons appear nearly at rest in the heliospheric frame, and as fast ions with velocity ~ $-\vec{V}_{\mathrm{sw}}$ in the solar wind frame, leading to rapid acceleration governed by the Lorentz force.

Immediately after ionization, PUIs populate a thermodynamically unstable velocity distribution known as a ring distribution. In velocity space, the particles occupy a narrow ring perpendicular to the local magnetic field, with a radius proportional to the perpendicular component of the solar wind speed. This configuration arises because the electric field accelerates the particles perpendicular to the magnetic field, while their parallel velocity initially remains unchanged, resulting in strong anisotropy with $T_{\perp} \gg T_{\parallel}$ (V.M. Vasyliūnas & G.L. Siscoe 1976; M.A. Lee & W.-H. Ip 1987). Such distributions contain significant free energy and are unstable to the growth of low-frequency electromagnetic fluctuations, most notably ion cyclotron instabilities (C.S. Wu & R.C. Davidson 1972; S.P. Gary 1993). These instabilities generate turbulent fluctuations that scatter the particles and regulate their evolution, as demonstrated by both linear theory and hybrid simulations (D. Winske et al. 1985; S.P. Gary et al. 1988).

As a consequence of these wave–particle interactions, the ring distribution does not persist long. Instead, PUIs undergo pitch-angle scattering, redistributing their velocities while approximately conserving their speed in the solar wind frame. This leads to the formation of a nearly isotropic shell distribution $\left|V - V_{\mathrm{sw}}\right| = V_{\mathrm{sw}}$ (e.g., L.L. Williams & G.P. Zank 1994). Depending on the level of turbulence and wave activity, the shell may remain partially filled or evolve into a fully isotropic “filled shell” distribution. Theoretical treatments beginning with V.M. Vasyliūnas & G.L. Siscoe (1976) demonstrated that strong scattering naturally drives this isotropization, a prediction supported by later kinetic models and simulations, particularly under conditions where the Alfvén speed is much smaller than the bulk flow speed (P.A. Isenberg 1997; G.P. Zank 1999).

As PUIs are convected outward with the solar wind, their velocity distribution continues to evolve through transport and diffusion processes. As the solar wind expands radially, the PUI population does not evolve in isolation: continuous addition of newly formed PUIs at different heliocentric distances laminate on new local pickup rings, while adiabatic—or more generally, polytropic—cooling shifts the distribution toward lower energies (V.M. Vasyliūnas & G.L. Siscoe 1976; H.J. Fahr & H. Fichtner 1995). In addition, stochastic interactions with turbulence and compressive structures produce velocity-space diffusion. The resulting distribution becomes increasingly 3-dimensional, departing from the simple shell morphology, and reflecting the integrated effects of transport, injection, and wave–particle interactions.

Observed PUI speed distributions exhibit a characteristic cutoff structure. In the spacecraft frame, PUI velocities range from near zero up to approximately twice the solar-wind speed. The sharp upper cutoff reflects the maximum particle speed attained during their gyromotion, while the transformation to the spacecraft frame merely determines how this physical limit is observed (E. Möbius et al. 1985; G. Gloeckler et al. 1993). In the solar wind frame, the distribution is concentrated near the cutoff at $V_{sw}$, consistent with the shell (G. Gloeckler & J. Geiss 1998). These nonthermal distributions, with clear high-speed cutoffs and occasional extended suprathermal tails, distinguish PUIs from the thermal solar wind proton population and provide key diagnostics of their kinetic evolution (G. Gloeckler et al. 1994).

As the solar wind expands outward, the PUI populations grow continuously due to the ionization of interstellar neutrals, while the density of the core solar wind decreases with distance. As a result, PUIs become increasingly important, contributing a substantial fraction of the total ion pressure beyond a few au and dominating the plasma pressure, as directly observed only by the Solar Wind and Pickup Ion (SWAP) instrument (D.J. McComas et al. 2008) beyond ~20 au (D.J. McComas et al. 2017, 2021, 2025a). Their presence significantly alters the global structure of the heliosphere, mediates energy partitioning at the termination shock, and contributes to the overall thermodynamic evolution of the solar wind (G.P. Zank et al. 2015; G. Livadiotis & D.J. McComas 2023c; G. Livadiotis et al. 2024b).

We summarize the current understanding of the evolution of the PUI distribution in four different phases (taken from G. Livadiotis & D.J. McComas 2025a):

(i) *Injection or Pickup phase*: Initial anisotropic ring distribution;

(ii) *Isotropization phase*: Wave-particle interactions scatter PUIs in pitch angle, transforming the initial ring distribution into a more isotropic shell distribution in velocity space;

(iii) *Polytropic cooling phase*: Polytropic (or adiabatic) expansion of PUIs traveling outward with the solar wind, leading to a reduction in their energy, so that the isotropic spherical shell distribution progressively approaches a spherical distribution; and

(iv) *Thermalization phase*: Mechanisms, such as stochastic acceleration and diffusion, thermalize PUIs into thermodynamic stationary states; once thermalized, the mature PUIs become part of solar wind’s suprathermal or energetic particle populations (K. Ogasawara et al. 2025), which are described by kappa distributions that determine the thermodynamics of the plasma protons in the heliosheath (G. Livadiotis et al. 2022; G. Livadiotis & D.J. McComas 2009, 2013; 2023a,b,c).

Despite this broad theoretical framework, developed over many decades, the expected idealized PUI distributions are not always clearly observed at 1 au. The velocity distribution, which should evolve from an anisotropic ring to a well-formed isotropic shell and then undergo cooling and diffusion, is often modified or obscured by several competing effects. A key factor is the limited time available for evolution. The solar wind takes only a few days to reach 1 au, while pitch-angle scattering and energy diffusion depend sensitively on local turbulence levels. Under weak turbulence conditions, scattering rates may be insufficient for full isotropization, leaving partially evolved or anisotropic distributions (D. Winske et al. 1985; S.P. Gary et al. 1988; P.A. Isenberg 1997; G. Livadiotis & D.J. McComas 2025b). The efficiency and spatial distribution of PUI production further complicate the situation. By 1 au, a significant portion of the interstellar neutral helium and almost all of the interstellar neutral hydrogen have already been ionized, so the local PUI source at and inside 1 au is weak. Farther out, the observed distributions represent an integration of particles generated over a wide range of heliocentric distances and evolutionary stages, effectively smoothing and broadening the ideal ring-to-shell transition (V.M. Vasyliūnas & G.L. Siscoe 1976; G. Gloeckler et al. 1993; G. Gloeckler & J. Geiss 1998).

Magnetic field geometry should also play an essential role. The clearest ring distributions are expected to form when the interplanetary magnetic field is nearly perpendicular to the solar wind velocity. However, at 1 au the Parker spiral geometry often produces oblique or quasi-parallel configurations, which is expected to reduce the effectiveness of the convective electric field and lead to more beam-like or asymmetric initial distributions rather than well-defined rings (M.A. Lee & W.-H. Ip 1987; P.A. Isenberg 1997). Variability in the magnetic field orientation, especially on timescales comparable to the proton gyroperiod, further blurs velocity-space structures.

For small fluctuations, ions tend to remain in their original pitch-angle hemisphere, whereas for sufficiently strong magnetic fluctuations, ions can cross through the 90° pitch-angle boundary, allowing transport between the two hemispheres. This can drive ring distributions toward more isotropic spherical shells. Nevertheless, one of the longest-standing problems in pickup-ion and cosmic-ray transport theory is what controls the rate at which particles cross the 90° pitch-angle barrier. Standard quasilinear theory predicts efficient pitch-angle scattering away from 90°, but often predicts very weak scattering at exactly 90°. Yet observations in some settings frequently imply that particles do cross between the two hemispheres much more readily than the simplest theory allows. The traditional pickup-ion picture assumes that self-generated Alfvén/ion-cyclotron waves rapidly scatter ions in pitch angle, producing the familiar bispherical-shell distributions. But if particles get “stuck” near 90°, then hemispheres remain partially disconnected and isotropization takes much longer.

Additional complexity arises from the highly variable solar wind environment and affects the evolved ring distribution due to its weak stability. Streams, shocks, and turbulence continuously modify PUI distributions during transport. Processes such as compressional heating, enhanced scattering, and shock acceleration distort the shell structure and generate suprathermal tails, further masking the underlying morphology (J.D. Richardson et al. 2008; G.P. Zank et al. 2015). Moreover, departures from simple adiabatic cooling due to stochastic acceleration and velocity diffusion lead to the kappa distributions (e.g., L.A. Fisk & G. Gloeckler 2014; G. Livadiotis & D.J. McComas 2013, 2025b).

While the long-term evolution of proton PUIs from ring to shell distributions is well understood theoretically, the distributions observed at 1 au reflect a complex interplay of limited evolution timescales, distributed sources, magnetic field geometry, solar wind variability, non-adiabatic processes, and instrumental constraints. These factors ensure that the idealized distribution is rarely observed in its pure form, and instead appears as a dynamically evolving, nonthermal structure shaped by the cumulative transport and interaction history throughout the heliosphere (G.P. Zank 1999; G. Gloeckler & J. Geiss 1998).

The complexity of the observed distributions has motivated decades of theoretical work seeking to identify the physical processes that govern PUI evolution. A brief summary of this development is useful before introducing the present formulation and its relation to previous studies.

The standard picture of PUI evolution originates with the pioneering work of V.M. Vasyliūnas & G.L. Siscoe (1976), in which newly ionized particles are accelerated by the solar-wind motional electric field and rapidly form a highly anisotropic ring distribution in velocity space. Wave-particle interactions subsequently scatter the particles in pitch angle, transforming the ring into a shell distribution that later evolves through transport, cooling, and diffusion processes (e.g., M.A. Lee & W.-H. Ip 1987; L.L., Williams & G.P. Zank 1994; Isenberg 1997).

The influence of magnetic-field fluctuations on this evolution has also been recognized for many years. Isenberg (1996) argued that directional fluctuations of the magnetic field broaden the effective distribution of newly created PUIs and reduce the free energy available for wave growth. Z. Németh et al. (2000) subsequently provided observational evidence that fluctuations of the heliospheric magnetic field significantly affect PUI scattering and transport. These studies established that newly born PUIs respond to the local fluctuating magnetic field and not solely to an idealized background mean field.

The implications of this coupling between PUIs and turbulence were explored further in studies of wave generation and heliospheric heating. G.P. Zank et al. (1996) and C.W. Smith et al. (2001) developed turbulence-transport models in which PUIs contribute to the generation and evolution of heliospheric fluctuations. P.A. Isenberg et al. (2003) proposed the dominant-turbulence hypothesis, emphasizing the role of pre-existing turbulence in regulating PUI isotropization and wave growth. Subsequent developments extended these ideas by incorporating improved treatments of PUI distributions, turbulence transport, and solar-wind heating (P.A. Isenberg 2005; C.W. Smith et al. 2006; P.A. Isenberg et al. 2010; 2023)

Additional studies examined the stability and subsequent evolution of PUI ring and shell distributions. E.J. Summerlin et al. (2014) investigated the stability of PUI ring distributions in the outer heliosheath, while V. Florinski et al. (2010; 2016) examined the stability, scattering, wave generation, and evolution of PUI rings and shells using theoretical and numerical approaches. These studies further highlighted the importance of wave-particle interactions and magnetic fluctuations in determining the subsequent evolution of PUI distributions.

While many of these studies focused on isotropization, wave generation, turbulence evolution, and heliospheric heating, their results also provided indirect support for the importance of magnetic-field fluctuations during the earliest stages of PUI evolution. In particular, the reduced wave growth, modified isotropization, and improved agreement with heliospheric heating observations obtained in these models suggest that PUIs interact with an already fluctuating magnetic environment rather than an idealized, perfectly ordered magnetic field. Thus, the importance of magnetic-field fluctuations to PUI evolution has long been acknowledged, even though the resulting velocity distribution itself was not investigated in those studies.

The present work builds upon this foundation but addresses a different problem. Previous studies established that magnetic fluctuations influence PUI isotropization, wave growth, turbulence evolution, and heliospheric heating; here we focus instead on the velocity distribution produced directly by the ensemble of local magnetic-field orientations. Because newly born PUIs respond to the instantaneous magnetic field rather than to a single mean-field direction, the fluctuating field naturally generates an ensemble of ring distributions rather than a single ring. We derive ring distributions corresponding to arbitrary magnetic-field orientations and construct their statistical superposition over the angular distribution of magnetic-field fluctuations. This formulation leads naturally to a superposed-ring distribution, allowing us to investigate the direct velocity-space consequences of magnetic-field intermittency. Although pitch-angle scattering may begin to operate concurrently, the superposition develops on much shorter timescales and can substantially modify the early PUI distribution, often becoming the dominant source of velocity-space broadening. As a result, it provides a natural framework for understanding several longstanding difficulties associated with idealized single-ring descriptions, including incomplete isotropization under weak turbulence, sensitivity to magnetic-field orientation, and the strong dependence of the evolving distribution on local solar-wind conditions. Our resulting formulation represents a complementary consequence of magnetic fluctuations: rather than examining how fluctuations modify scattering, wave growth, turbulence evolution, or heliospheric heating, we investigate how the ensemble of fluctuating field directions directly shapes the PUI velocity distribution itself. In particular, this formulation exhibits several distinguishing properties:

(a) The construction of the superposition of rings is effectively simultaneous for the whole ensemble of rings compared to the time scale of pitch-angle scattering, which was the fastest among the prior known phases of PUI evolution. The ratio of the respective time scales equals the ratio of the two length scales (since both processes are advected by the solar wind speed). However, the turbulence correlation length that characterizes the magnetic fluctuations is about $10^6$-$10^7$ km, or of the order of 0.01 au, while the scattering is of the order of 0.1 au (e.g., L. Saul et al. 2007).

(b) The mean magnetic field direction is not critical; even when the mean magnetic field is nearly parallel to the flow its fluctuations are not, leading to significant production of PUI superposed rings;

(c) the magnetic fluctuations constitute a stable distribution, associated with thermodynamics and the central limit theorem. Therefore, the “superposed ring distribution” is quite stable, in contrast to highly unstable individual ring distributions that are subject to pitch angle scattering.

(d) The superposition of rings integrates all the possible directions of the fluctuating field, thus crossing the hemispheres for fluctuations with large angular deviation from the mean field. Strong magnetic fluctuations can inject PUIs across the 90° pitch-angle boundary, connecting the two hemispheres and driving the evolution from ring distributions toward bispherical or nearly isotropic shells. The superposed ring distribution does not have the weak scattering at 90° problem as it integrates all the orientations without any distinction among them.

The paper is organized as follows. Section 2 presents the angular distribution of rings from a thermodynamic origin of the distribution of the polar and azimuth angles that characterize the magnetic field direction of each ring. Section 3 demonstrates the impact of field fluctuations vs. their average. Section 4 derives the ring distribution function that corresponds to an arbitrary direction of a fluctuating field, while Section 5 combines all findings to derive the local superposition of the ring velocity distributions, leading to the superposed ring distribution. Section 6 shows the relative ineffectiveness of pitch-angle scattering as the standard deviation of the superposition of ring velocity distributions increases. Finally, Section 7 shows the total distribution of velocities after the integration of all the superposition of ring distributions along the solar wind flow, from a solar wind source near the Sun to the point of observation near 1 au. Section 8 summarizes the conclusions and discusses the implications of the theory, while three appendices support important of the derivations in the paper.

## 2. The angular distribution

The angular distribution provides the distribution function of the two independent angles involved in the 3-D vector direction, the polar angle $\vartheta$ and the azimuth $\varphi$. The polar angle projects a unit vector on the pole of symmetry (polar axis) characterizing the direction of this vector, while the azimuth indicates the rotational direction in the plane perpendicular to the polar axis. The distribution of these angles is stationary and associated with thermodynamics. In particular, the stationary distribution of the deviations of some physical quantity represented by a vector (e.g., velocity or magnetic field) has a specific formulation when associated with thermodynamics; this 3D probability distribution is marginalized over the magnitude (that is, integrated over all the ensemble of magnitudes), keeping only the angular variables, so it turns into just an angular distribution of thermodynamic origin.

The formulation of the distribution function particle velocities is based on the requirement to be stationary, which means being in thermodynamic equilibrium. The existence of stationarity is sufficient for deriving the most generalized form of this distribution function (G. Livadiotis 2018). The concept of entropy defect completes this picture as it arrives at the same conclusion but without the necessity of the existence of stationarity (G. Livadiotis & D.J. McComas 2021; 2022; 2023a;b; 2024; G. Livadiotis et al. 2024a; 2025).

The meaning of stationarity extends even beyond the thermodynamic framework. Any physical quantity that results from the sum of many random contributions—regardless of the specific form of their individual probability distributions—tends, under very general conditions (notably independence and finite variance), to approach a Gaussian distribution when properly rescaled; this is the essence of the classical Central Limit Theorem and explains the widespread appearance of Gaussian distributions in nature. However, when the underlying variables are not independent but instead exhibit statistical correlations or heavy-tailed behavior, these assumptions fail, and the theorem is generalized to the $q$-Central Limit Theorem (e.g., S. Umarov et al. 2008; M.G. Hahn et al. 2010; see also: M. Gell-Mann & C. Tsallis 2004; C. Tsallis 2023), according to which sums of such correlated variables converge instead to $q$-Gaussian distributions. Importantly, these $q$-Gaussian distributions are mathematically equivalent to the widely used kappa ($\kappa$) distributions—commonly observed in space and astrophysical plasmas—through a simple parameter transformation (e.g., $q=1+1/\kappa$) or closely related forms depending on normalization), showing that the same universal attractor can be expressed either in the language of nonextensive statistics ($q$) or plasma physics ($\kappa$) (G. Livadiotis & D.J. McComas 2009; G. Livadiotis 2017).

The distributions of particle velocities and magnetic field fluctuations in space and astrophysical plasmas are both naturally described by kappa distributions, reflecting different manifestations of stationarity in complex, correlated systems. In the case of particle velocities, kappa distributions arise from the establishment of a stationary thermodynamic state—i.e., a generalized equilibrium characterized by nonextensive entropy—where collisions are insufficient to drive the system to a Maxwell-Boltzmann (MB) distribution, even though the system still maintains a well-defined temperature and stationary energy distribution.

Similarly, the magnetic field vector exhibits fluctuations that follow the statistics of a $q$-Gaussian or kappa distribution (e.g., L.F. Burlaga & A.F. Vinas 2005; G. Consolini et al. 2009; X.Y. Li et al. 2009; A.F. Viñas et al. 2015; M.J.A. Bolzan 2018; W.M. Macek et al. 2023; L.Y. Khoo et al. 2025; M.E. Cuesta et al. 2025), because turbulent plasma environments evolve toward a statistically stationary state in which the fluctuations themselves maintain persistent correlations and non-Gaussian variability. Then, a kappa distribution emerges as the natural statistical attractor associated with stationarity in the presence of correlations: thermodynamic stationarity governs the particle kinetics, while dynamical stationarity of turbulence governs the magnetic field, leading to a unified description of plasma variability through the same *q*-Gaussian or kappa functional form.

The connection with turbulence of these distributions is clear: Turbulence is the dynamical process that generates these fluctuations, but it is the intermittent dissipation within turbulence that produces the form of kappa distributions. In space plasmas like the solar wind, intermittent magnetic structures are a fundamental part of the energy cascade, and their statistics are well described by these distributions; (e.g., see: G. Livadiotis 2015; 2017; and Table 1 in D.J. McComas et al. 2025b).

A distribution of a vector quantity inherently involves both its magnitude and its directional (angular) components. In many applications, the primary interest lies in the magnitude, so the distribution is obtained by integrating over the angular variables, effectively reducing the problem to a scalar dependence. For example, integrating an anisotropic velocity distribution over all directions yields a distribution in speed or kinetic energy. However, in situations where the directional variations are of primary importance, the procedure is reversed: one integrates over the magnitude to isolate the angular dependence, leading to an angular (or directional) distribution (e.g., G. Livadiotis et al. 2026). Such cases arise, for instance, in the study of particle beams interacting with a background medium, where the thermodynamic or collisional processes shape the angular scattering profile (e.g., M. Zi et al. 2025). The resulting angular distribution provides the underlying interaction dynamics, anisotropies, and correlations of the system, and it is used in angular scattering modeling (e.g., W. Yang 2024).

In this work, our interest lies in the distribution of magnetic field fluctuations, and specifically, their angular distribution. The magnetic field unit vector fluctuates around the direction of the mean field vector, so the angular distribution around the mean field is derived after integrating over the field magnitude. Therefore, we start from the $d$-dimensional kappa distribution of the magnetic field fluctuations around its mean vector, $\delta\vec{B} \equiv \vec{B} - \left\langle \vec{B} \right\rangle$, that is,

$$f(\delta\vec{B}) = (2\pi)^{-\frac{d}{2}} \sigma_B^{-d} \mathrm{A}_d(\kappa_0) \cdot \left[ 1 + \kappa_0^{-1} (2\sigma_B^2)^{-1} \delta\vec{B}^2 \right]^{-\kappa_0 - 1 - \frac{1}{2}d}, \ \delta\vec{B} \equiv \vec{B} - \left\langle \vec{B} \right\rangle, \tag{1}$$

with the limiting case of MB distribution approached as $\kappa_0 \to \infty$,

$$f(\delta\vec{B}) = (2\pi)^{-\frac{1}{2}d} \sigma_B^{-d} e^{-(2\sigma_B^2)^{-1} \delta\vec{B}^2} . \tag{2}$$

We use the fluctuating field values normalized to the mean field magnitude, $\langle B \rangle = \left| \left\langle \vec{B} \right\rangle \right|$,

$$\sigma_{\ln B} \equiv \sigma_B / \langle B \rangle , \ b \equiv B / \langle B \rangle . \tag{3}$$

Therefore, the 3D distribution function becomes

$$f_B(b, U) = (2\pi)^{-\frac{3}{2}} \sigma_{\ln B}^{-3} \mathrm{A}_3(\kappa_0) \cdot \left[ 1 + \kappa_0^{-1} \cdot (2\sigma_{\ln B}^2)^{-1} \cdot (1 + b^2 - 2b \cdot U) \right]^{-\kappa_0 - \frac{5}{2}} , \tag{4}$$

where the angular argument involved in the base of the distribution is $U = U(\cos\vartheta, \varphi) \equiv \hat{B} \cdot \langle \hat{B} \rangle$. Figure 1 shows this distribution for $\kappa_0 \to \infty$ and $\sigma_{\ln B} = 1$. We consider a fixed Cartesian system with the flow representing the *z*-axis, the *x*-axis is set so that the mean field lies in the *x*-*z* plane, while the *y*-axis is defined accordingly for a orthonormal base.

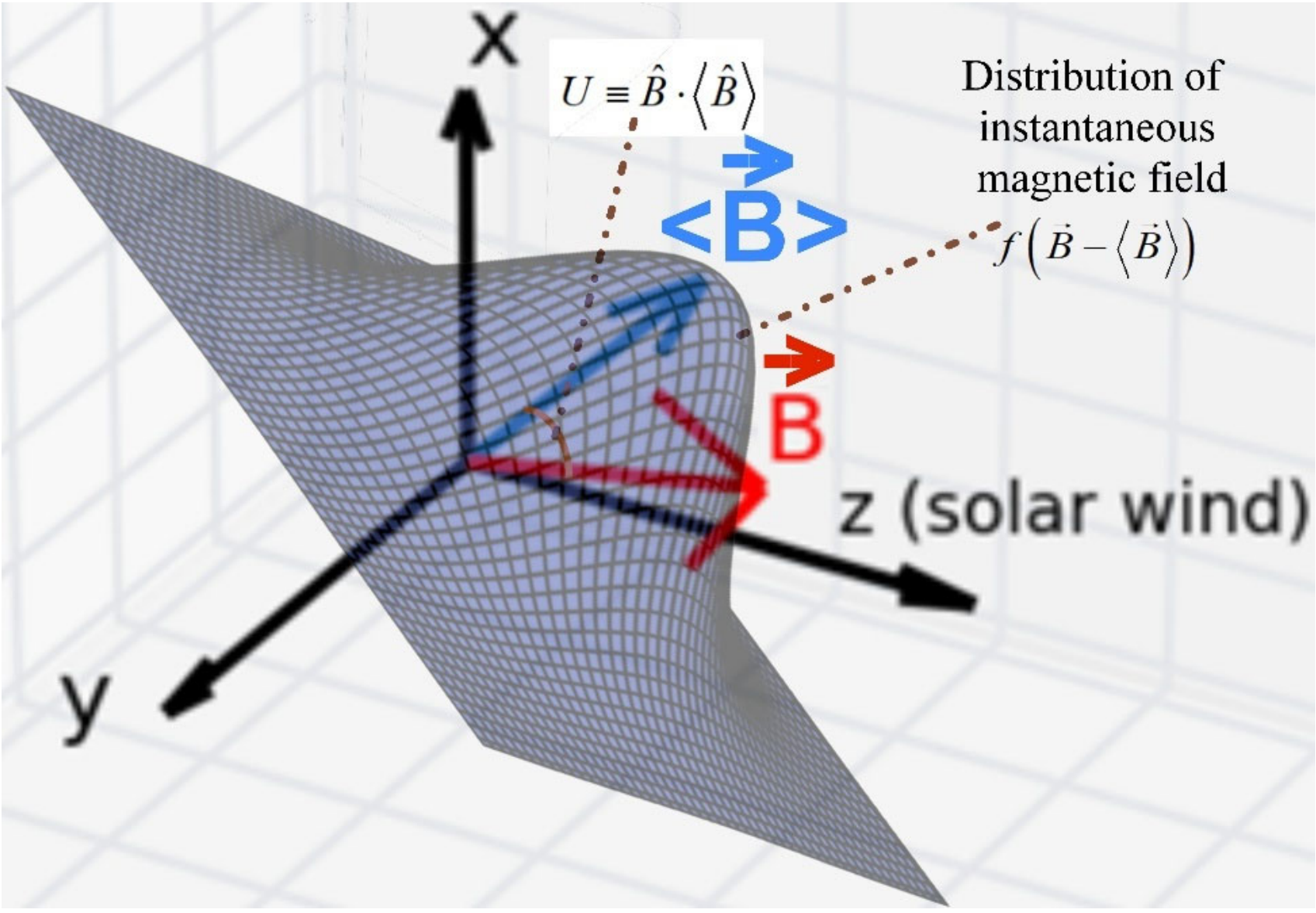

**Figure 1.** Sketch of the thermodynamic distribution of the instantaneous magnetic field (red) as it fluctuates around the mean field (blue). The direction of the mean field lies in the *x*-*z* plane (forming a polar angle $\vartheta_{\mathrm{b}}$ with z axis), while the fluctuating magnetic field vector has an arbitrary direction in space. Each field orientation generates a distinct PUI ring distribution, and the ensemble of all such rings forms the local superposed-ring distribution.

The angular argument $U$ expands to

$$U \equiv \hat{B} \cdot \langle \hat{B} \rangle = \sin\vartheta \cos\varphi \sin\vartheta_{\mathrm{b}} + \cos\vartheta \cos\vartheta_{\mathrm{b}} = \cos\varphi \cdot \sqrt{1 - c^2} \sqrt{1 - c_{\mathrm{b}}^2} + \mathrm{c}\,\mathrm{c}_{\mathrm{b}} \ , \tag{5}$$

by setting the mean field in the *x*-*z* plane (without any loss of generality).

Then, the angular distribution is given by integrating (4) over all the field magnitudes

$$f_{\Omega}(\cos\vartheta, \varphi) = \int\limits_0^{\infty} f_B(b, \cos\vartheta, \varphi) b^2 db \ . \tag{6}$$

In particular, a PUI ring distribution depends only on the polar angle $\vartheta$, thus, we are specifically interested in the distribution of the polar angle, or its cosine,

$$f_{\vartheta}(\cos\vartheta) = \int_0^{2\pi} \int\limits_0^{\infty} f_B(b, \cos\vartheta, \varphi) b^2 db \, d\varphi \ , \tag{7}$$

with the normalization taken over $0 \leq \vartheta \leq \pi$ or $-1 \leq \cos\vartheta \leq 1$, i.e., $\int_{-1}^{1} f_{\vartheta}(\cos\vartheta)\, d\cos\vartheta = 1$. Note that the integration over the azimuth can be analytically derived, though the result is a complicated special function (see Appendix A).

Figure 2 shows the angular distribution of the fluctuating magnetic field vectors around its mean field, expressed as a function of $c \equiv \cos\vartheta$, plotted for four different standard deviations of the fluctuations $\sigma_{\ln B}$. The angular distribution is determined for three different directions of the mean field, that is, perpendicular to the flow ($c_{\mathrm{b}} = 0$), parallel to the flow ($c_{\mathrm{b}} = 1$), and halfway between at 45° ($c_{\mathrm{b}} = 1/\sqrt{2}$). Also, the distribution plots are shown in panels corresponding to three values of kappa $\kappa_0$, in order to illustrate various different stationary states: near classical equilibrium described by Gaussian description, for $\kappa_0 \rightarrow \infty$; near anti-equilibrium, the stationary state lying furthest from the previous Gaussian equilibrium, for $\kappa_0 \rightarrow 0$; and a characteristic value that separates the plasmas near and far from Gaussian equilibrium, and is frequently observed in space plasmas, for $\kappa_0 \rightarrow 1$ (G. Livadiotis & D.J. McComas 2010a,b). Practically, we use the values of kappa $\kappa_0 = 10$ and $\kappa_0 = 0.3$ to demonstrate the states near and far from equilibrium as explained below.

As already discussed, the Gaussian description coincides with the MB formulation specifically for the statistics of the velocity vector. Practically, a value of kappa near $\kappa_0 \sim 10$ or larger has no significant difference with the Gaussian description (a MB distribution). There are several measures of defining the thermodynamic distance from the classical thermal equilibrium but the consistent one is given by the unified formula $M_D = D / (2\kappa_0 + D)$ (G. Livadiotis 2015); the correlation among particle velocities corresponds to $D = 3$ (G. Livadiotis & D.J. McComas 2011) and the metastability measure to $D = 4$ (G. Livadiotis & D.J. McComas 2010b,c). Here we use an average of these two measures, $(M_3 + M_4)/2$, and the values of $\kappa_0 = 10$ and $\kappa_0 = 0.3$ have the same thermodynamic distance from equilibrium ($\kappa_0 \rightarrow \infty$) and anti-equilibrium ($\kappa_0 \rightarrow 0$), respectively.

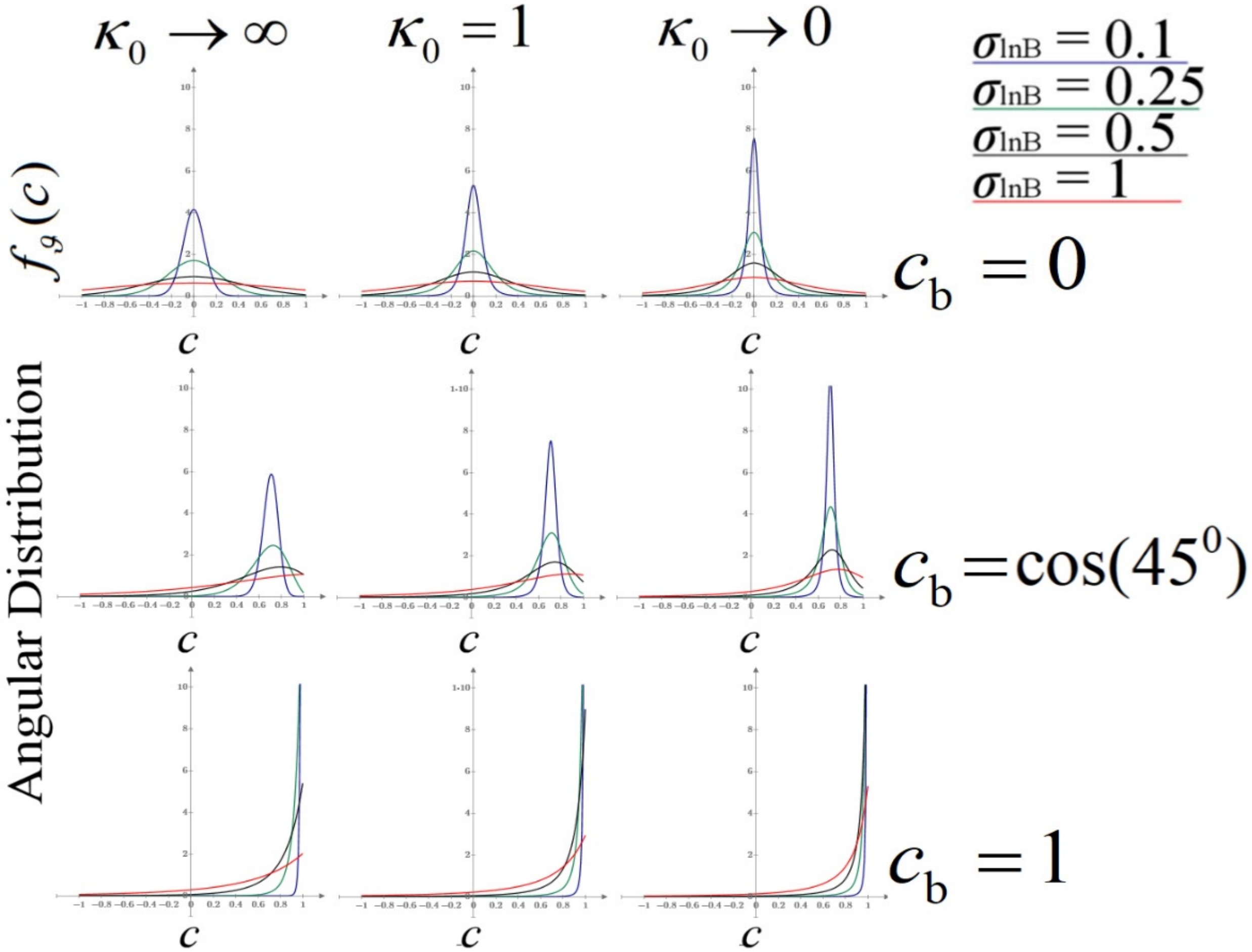

**Figure 2.** Plots of the angular distributions derived from kappa distributions (that describe the stationary limiting case associated with the generalized Central Limit Theorem, Umarov et al. 2008, and thermodynamics, G. Livadiotis 2018), after integrating over all values of the magnitude and azimuth of the fluctuating field vector. The three columns show panels with three different and characteristic values of the parameter kappa $\kappa_0$ that describes and labels the stationary states out of the classical Gaussian stationary state; precisely, the first column has $\kappa_0 = 10$ and the last one $\kappa_0 = 0.3$; (kappa values larger than $\kappa_0 \sim 10$ and smaller than $\kappa_0 \sim 0.3$ do not produce any significant qualitative changes in the graphs). The three rows show panels with three different values of $c_{\mathrm{b}} \equiv \cos\vartheta_{\mathrm{b}}$, where the cosine of the polar angle $\vartheta_{\mathrm{b}}$ measures the direction of the mean field from the flow along the *z*-axis. Finally, each panel plots four different values of $\sigma_{\ln B}$, 0.1 (blue), 0.25 (green), 0.5 (black), and 1 (red).

## 3. The impact of the distribution of magnetic field fluctuations

The interplanetary magnetic field measured near 1 au exhibits strong variability over a wide range of temporal scales, from seconds (or less) to days, reflecting the turbulent and intermittent nature of the solar wind. Empirically, the probability distribution of its fluctuations is not Gaussian but instead displays heavy tails, often well described by *q*-Gaussian, or equivalently, kappa distributions. This implies that large deviations from the mean are more frequent than would be expected under Guassian statistics, a signature of non-equilibrium processes and long-range correlations.

However, in practice, observations cannot capture instantaneous values of the magnetic field. Rather, each measurement corresponds to an average over a finite sampling interval determined by the instrument cadence and integration time. These short-time averages effectively smooth out the most extreme fluctuations. Consequently, even if the underlying “true” distribution is strongly non-Gaussian, what is recorded is a distribution of averaged values. This averaging process reduces variance and suppresses the contribution of rare, large-amplitude events, introducing a bias toward moderate values.

When considering ensembles of such measurements, one is therefore not directly sampling the intrinsic distribution of the turbulent field, but instead the distribution of its local means over the measurement timescale. Due to the central limit tendency inherent in averaging, these distributions are typically narrower and closer to Gaussian than the underlying $q$-exponential form. The degree of this convergence depends on the ratio between the averaging time scale and the characteristic correlation time of the fluctuations. If the averaging window is comparable to or larger than the correlation time, then, the resulting distribution of means deviates significantly less than its $q$-Gaussian behavior.

Consequently, there is a fundamental observational limitation: lower cadence magnetic field appears less intermittent and less heavy-tailed than it truly is. The large intrinsic fluctuations that characterize the solar wind turbulence are partially hidden by the measurement process itself. This implies that care must be taken when interpreting statistical properties derived from in situ data, as they may underestimate the true level of variability and intermittency present in the system. This limitation is fundamental and persists irrespective of instrumental accuracy or sampling cadence, since every measurement represents an average over a finite temporal and spatial interval. Consequently, fluctuations existing on smaller scales than the measurement resolution remain unresolved and contribute only through their averaged effect. Although higher sampling cadence reduces the range of unresolved scales, it cannot remove it completely; therefore, some suppression of variability and intermittency is unavoidable in any observational dataset.

We demonstrate this as follows: In Figure 3, we produce pseudo-values of a magnetic field component (denoted with $B$), normally distributed with mean magnetic field $\langle B \rangle = 10$ nT and standard deviation $\sigma = 10$ nT (i.e., $\sigma_{\ln B} = 1$). The plot shows both the timeseries of the fluctuations, for an arbitrary time unit $\delta\tau$, and of their mean values, averaged every $N \cdot \delta\tau$.

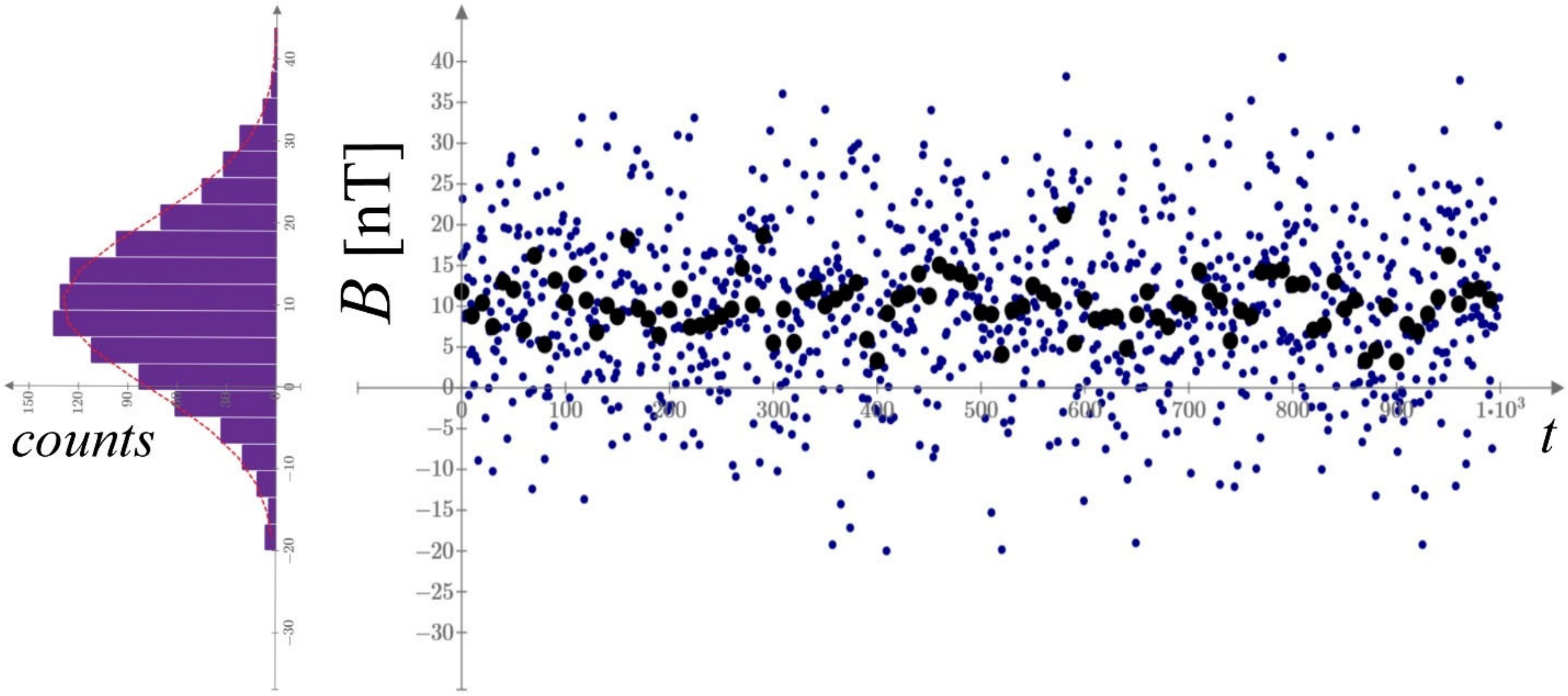

**Figure 3.** Time series of a magnetic field component 1000 pseudo-values, normally distributed around the mean field $\langle B \rangle = 10$ nT with standard deviation $\sigma = 10$ nT (i.e., $\sigma_{\ln B} = 1)$. Also plotted are the mean values, estimated over adjacent sampling intervals of $N=10$ points. As expected, their statistical deviation is smaller; the standard deviation of the sampled averaged values is represented by the standard error of the sampling $\sigma / \sqrt{N}$.

At any given instant, the magnetic field participates directly in a variety of physical processes in space plasmas. For example, magnetic reconnection at current sheets depends sensitively on the local magnetic field magnitude and orientation (e.g., E.N. Parker, 1957; P.A. Sweet 1958; H.E. Petschek 1964; R.M. Kulsrud 2001); particle acceleration in shocks and turbulence is governed by magnetic fluctuations (e.g., A.R. Bell 1978; R.D. Blandford & J.P. Ostriker 1978; L. O’C. Drury 1983; V.N. Zirakashvili & V.S. Ptuskin 2008); wave–particle interactions depend on the instantaneous field magnitude and its gradients (e.g., A.A. Vedenov et al. 1961; C. F. Kennel & F. Engelmann 1966; T.H. Stix 1992); and transport processes such as diffusion and scattering of energetic particles are controlled by the magnetic field variability (e.g. J.R. Jokipii 1966; A.B. Rechester & M.N. Rosenbluth 1978; J. Giacalone & J.R. Jokipii 1999; L.Y. Khoo et al. 2025) and topology (J.A. Krommes et al. 1978; M.-C. Firpo 2024). In all these cases, the magnetic field does not merely provide a background condition—it actively enters nonlinear interactions that determine rates, thresholds, and efficiencies of the physical processes involved.

However, the magnetic field is not constant, and instead, exhibits strong, intermittent fluctuations across a wide range of scales, and—as discussed earlier—the true distribution of these fluctuations is even broader than what is typically reported due to instrumental averaging. This means that the magnetic field value at any instant can deviate significantly from its mean, and these deviations are not rare events but an intrinsic feature of the system. Each fluctuation, depending on its amplitude and duration, can contribute very differently to the outcome of a given process. For instance, a brief but intense spike in the magnetic field may dominate reconnection rates or trigger localized particle energization, even though it contributes negligibly to the average field. In particular, if the probability distribution of magnetic fluctuations possesses sufficiently heavy tails, the cumulative energetic-particle production would not be adequately characterized by mean-field quantities alone but instead would be governed by the intermittency statistics of the turbulent magnetic field. This is analogous to how dissipation in hydrodynamic turbulence is concentrated in intermittent structures rather than being uniformly distributed throughout the flow (e.g., K.R. Sreenivasan & R.A. Antonia 1997; V. Zhdankin et al. 2016).

This leads to a crucial implication: the contribution of the magnetic field to any nonlinear physical process cannot be faithfully represented by simply inserting its mean value into the governing equations. Most plasma processes depend nonlinearly on the field (e.g., proportional to powers, gradients, or threshold exceedances), so that large fluctuations—despite being relatively infrequent—can have a disproportionately large impact. Therefore, the relevant quantity is not the average field, but the entire probability distribution of the fluctuating field. The process effectively samples the distribution of the magnetic field, weighting different regions of that distribution according to the nonlinear dependence of the underlying physics.

A more appropriate framework is therefore statistical: one must evaluate how each possible value of the magnetic field contributes to the physical process and construct a corresponding distribution of impacts. That is, instead of mapping a single average field to a single outcome, one maps the full distribution $f(\vec{B})$ to a distribution of responses $f\left[R(\vec{B})\right]$, where $R(\vec{B})$ denotes a physical process caused by the magnetic field vector through a nonlinear coupling (e.g., acceleration rate, diffusion coefficient, reconnection efficiency). This transformation incorporates the nonlinear coupling between field and process, which naturally accounts for the enhanced role of extreme events.

Only after this step—once the full distribution of impacts has been determined—is it meaningful to compute an average or expectation value for the physical outcome. Importantly, this average will generally differ from the result obtained by applying the physical law to the mean field. In other words, $\left\langle R(\vec{B}) \right\rangle \neq R\left(\left\langle \vec{B} \right\rangle\right)$. This inequality formalizes the intuitive statement that “the average of an action is not equal to the action on an average.”

In space plasmas, intermittency and heavy-tailed statistics are not peripheral details; they are central to determining the effective behavior of the system. Ignoring the distribution of fluctuations leads to systematic misestimation (or misrepresentation) of key processes such as energy transfer, heating, and particle acceleration. Therefore, a complete and realistic description of such systems must treat fluctuations as fundamental ingredients, not as just small perturbations around an average state.

For **PUIs and their distribution**, the role of magnetic field fluctuations is not merely mathematical but physically essential. It means that the ring distribution of the mean field must be replaced by the distribution of the rings that are superposed together. In Figure 4 we demonstrate the difference between distributions of cut-off speeds when these are constructed by fluctuating magnetic field data or by their average values. For this, we produce pseudo-values of $\cos\vartheta$ to be proportional to $\beta_i \equiv |B_i|^p \, sign(B_i)$ so that the interval $-1 \leq \cos\vartheta \leq 1$ is scaled to $\beta_{\min} \leq \beta_i \leq \beta_{\max}$, using the pseudo-values of the magnetic field component shown in Figure 2. These angles are used for deriving the cut-off speed $V_{\max} = 2V_{sw} \cdot \sin\vartheta$ with $V_{sw} = 400 \text{km/s}$. We observe that as the number of $N$ time steps used for averaging increases, the distribution of the $V_{\max}$ speeds shrinks; therefore, the distribution and the statistical moments of the $V_{\max}$ speeds originating from an average field is significantly different than those produced from the actual fluctuating field.

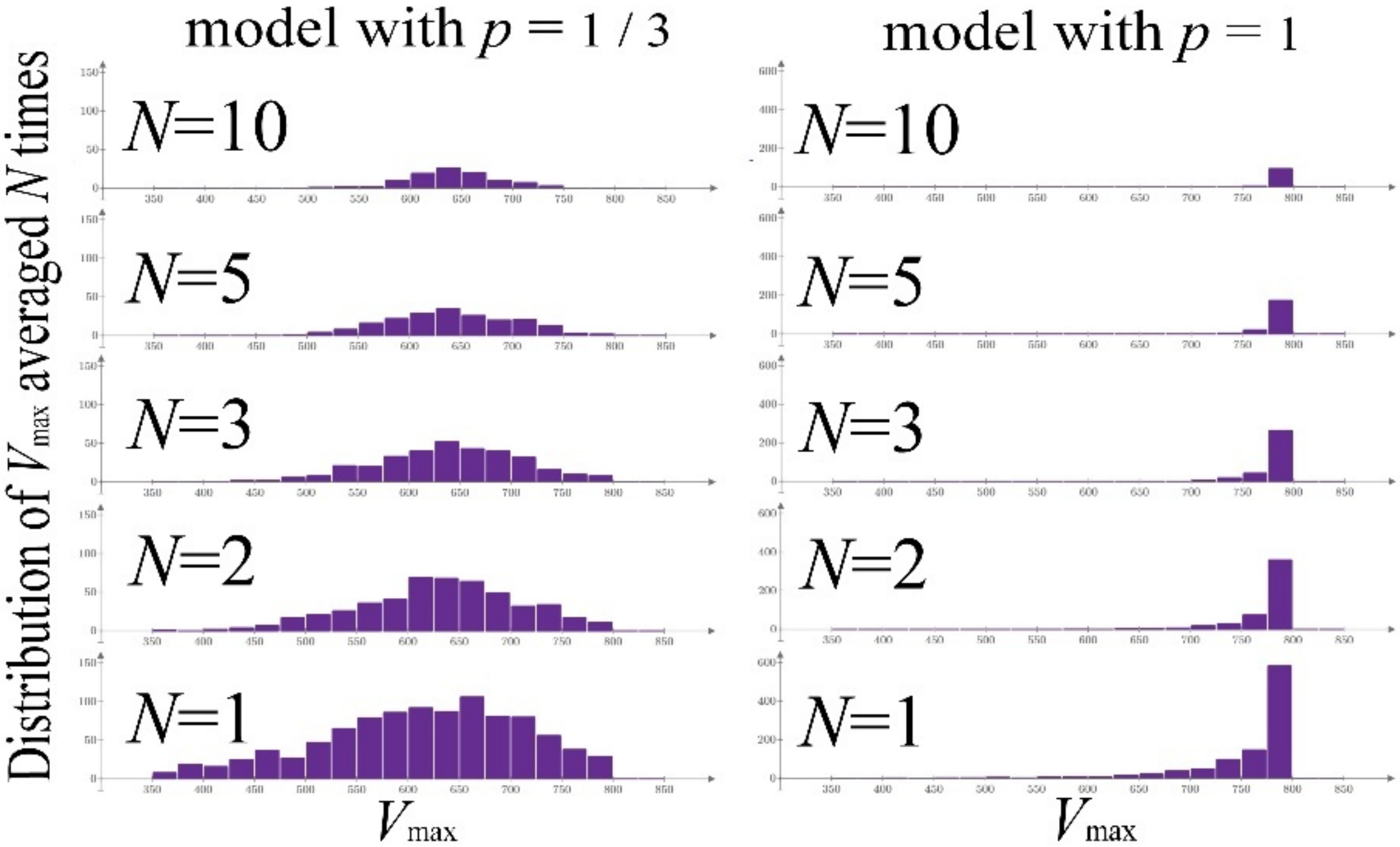

**Figure 4.** Distributions of cut-off speeds of PUI distributions. These correspond to pseudo-values of the polar angle measuring the direction of the fluctuating magnetic field. The toy-model used for deriving the polar angles is setting the cosine to be proportional to the field magnitude to an exponent $p$, for two cases, $p$=1/3 (left panels) and $p$=1 (right panels). The distributions are constructed by the original fluctuating magnetic field data ($N$=1) or by their mean values, averaged over a sample of adjacent $N$ points.

## 4. The ring distribution

Once a new PUI is created, it is born with a ring distribution in the solar-wind frame (in the approximation that the field is stable over a gyro-period, which is typically of the order of ~10 s at 1 au).

When the fluctuations are faster than the gyro-period, then the pickup process is more complicated than simply generating rings and the distributions become nonstationary, rather than being governed by thermodynamics. However, there is a whole ensemble of magnetic fields, and for any given time scale of fluctuations, there are always fields that form rings and fields that do not. Their separation is set by their time scales: those fields with gyroperiod smaller than the time scale of fluctuations form rings and contribute to the superposition. The time scale of fluctuations is the correlation time, that is, the turbulence correlation length ($L_{\mathrm{C}} \sim 0.01$ au) over the solar wind speed ($V_{\mathrm{sw}} = 400$ km/s), is about an hour. A gyroperiod of this time scale corresponds to magnetic field strength of about 0.003 nT; in general, this lower limit formulates as $B \sim 2\pi (m_{\mathrm{p}} / e) \cdot V_{\mathrm{sw}} / L_{\mathrm{C}}$. Any field magnitude larger than this lower threshold is capable of generating ring distributions. This acts as a lower cutoff in the integration of field magnitudes, as shown by Eq.(6), but is an extremely small value that has practically no influence on the integral.

The ring distribution can be approximated either using a delta or theta function; the first description expresses the PUI velocity vector on the ring distribution, e.g., $f(V, c) \propto \delta(V - V_{\mathrm{sw}}) \delta(c - \cos\vartheta)$, where $\vartheta$ is the angle between the instantaneous magnetic field and the solar wind flow; the second description uses the Heaviside theta function, which is rather more convenient for describing the speed or the energy on the same ring distribution, $f(V, \cos\vartheta) = g(V, \cos\vartheta) \cdot \Theta[V_{\max}(\cos\vartheta) - V]$. For this study, we adopt the theta description as we wish to determine the PUI speed and energy distributions; the statistical weight $g(V, \cos\vartheta)$ and the cut-off speed $V_{\max}(\cos\vartheta)$ are yet to be determined.

For a PUI ring distribution in the heliospheric frame, once the angle between the field and the flow ($\vartheta$ or $\cos\vartheta$) is fixed, the particle velocities lie on a one-dimensional curve in velocity space that can be fully parameterized by the gyrophase $\phi$. The gyrorotation implies angular equidistribution of the gyrophase, $g_{\phi}(\phi) = 1 / (2\pi)$ (uniform for a full ring). The probability distribution $g_{\phi}$ can be defined when a ring orbit exists, that is, for gyroperiods equal or larger the correlation time, but also when the ring is populated, i.e., some large number of PUIs exists forming a ring distribution all added at nearly the same field direction. The first requirement has already examined: when the magnetic field is larger than its lowest cutoff value (~0.003 nT) corresponds to gyroperiods equal or larger the correlation time. The second requirement is also fulfilled: The number density of the produced PUIs in time scale $\tau$ is approximately given by $n_{\mathrm{pui}}^{\mathrm{new}} \sim n_{\mathrm{H}} \nu_i \tau$, which involves the collision rate $\nu_i \sim n_{\mathrm{sw}} \sigma_{\mathrm{xe}} V_{\mathrm{sw}}$; (the exact derivation is described in Section 7). Within one gyroperiod $\tau \sim T_g$ the density becomes $n_{\mathrm{pui}}^{\mathrm{new}} \sim n_{\mathrm{H}} \nu_i T_{\mathrm{g}}$. Then, the number of particles in the ring distribution is $N_{\mathrm{pui}}^{\mathrm{new}} \sim n_{\mathrm{pui}}^{\mathrm{new}} \cdot 2\pi r_{\mathrm{g}} {b_{\mathrm{int}}}^2 \sim 2\pi r_{\mathrm{g}} (n_{\mathrm{pui}}^{\mathrm{new}})^{1/3} \sim V_{\mathrm{sw}} T_{\mathrm{g}} (n_{\mathrm{H}} \nu_i T_{\mathrm{g}})^{1/3}$, where the respective volume $2\pi r_{\mathrm{g}} {b_{\mathrm{int}}}^2$ involves the gyroradius $r_{\mathrm{g}} \sim V_{\mathrm{sw}} T_{\mathrm{g}} / (2\pi)$ and the interparticle distance $b_{\mathrm{int}} \sim (n_{\mathrm{pui}}^{\mathrm{new}})^{-1/3}$. For $n_{\mathrm{H}} \sim 0.1 \mathrm{cm}^{-3}$,

$V_{\mathrm{sw}} \sim 400\,\mathrm{km\ s^{-1}}$, $\sigma_{\mathrm{xe}} \sim 2\cdot 10^{-15}\,\mathrm{cm^2}$, $n_{\mathrm{sw}} \sim 5\,\mathrm{cm^{-3}}$, $B \sim 5\,\mathrm{nT}$, thus, $r_{\mathrm{g}} \sim 800\,\mathrm{km}$, $T_{\mathrm{g}} \sim 13\,\mathrm{s}$, $\nu_i \sim 4\cdot 10^{-7}\,\mathrm{s^{-1}}$, leading to $n_{\mathrm{pui}}^{\mathrm{new}} \sim 5.2\cdot 10^{-7}\,\mathrm{cm^{-3}}$, $b_{\mathrm{int}} \sim 1.3\,\mathrm{m}$, and $N_{\mathrm{pui}}^{\mathrm{new}} \sim 1.3\cdot 10^{7}$. Therefore, we can derive an upper limit of the magnetic field magnitude through $B \sim (V_{\mathrm{sw}} / N_{\mathrm{pui}}^{\mathrm{new}})^{3/4} (n_{\mathrm{H}} \nu_i)^{1/4} (2\pi m_{\mathrm{p}} / e)$. If we assume a well-populated orbit to be at least $N_{\mathrm{pui}}^{\mathrm{new}} \sim 10^2$, then, it is required $B$ smaller than $10^{4.5}$ nT, which can be practically represented by integrating the field magnitudes to infinity. Therefore, any field magnitude within the two thresholds,

$$(2\pi m_{\mathrm{p}} V_{\mathrm{sw}} / e) \cdot L_{\mathrm{C}}^{-1} < B < (2\pi m_{\mathrm{p}} V_{\mathrm{sw}} / e) \cdot (N_{\mathrm{pui}}^{\mathrm{new}\,-3} n_{\mathrm{H}} n_{\mathrm{sw}} \sigma_{\mathrm{xe}})^{1/4},$$

is capable of generating ring distributions; for normal heliospheric condition at 1 au, the double condition becomes: $3\cdot 10^{-3} < B / [\mathrm{nT}] < 3\cdot 10^{4}$.

All the observable quantities that characterize the PUI velocity, i.e., the scalar velocity components—such as $V_x$, $V_y$, $V_z$, or the magnitude $V$, are functions of the gyrophase. Therefore, the corresponding distributions $f_x(V_x)$, $f_y(V_y)$, $f_z(V_z,)$, or $f(V)$ are not independent but arise as marginal distributions of $g_\phi(\phi)$ via the mappings $V_{x,y,z} = V_{x,y,z}(\phi)$ or $V = V(\phi)$. Each is obtained through the standard change-of-variables formula $f_{x,y,z}(V_{x,y,z}) = \sum g(\phi) / \left| V'_{x,y,z}(\phi) \right|$ or $f(V) = \sum g(\phi) / \left| V'(\phi) \right|$, where the sum accounts for multiple roots, and depends only on the uniformity of $\phi$ and the functional form of $V_{x,y,z}(\phi)$. Consequently, these 1D distributions are all projections of the same underlying 1D structure: specifying any one of them (together with the fixed geometry) is sufficient, in principle, to reconstruct the full ring, since for each $\phi$ there is a unique triplet $V_{x,y,z}(\phi)$ and magnitude $V(\phi)$.

In the following, we first derive the distribution of speeds of the PUI ring distribution, $f(V)$, in detail and then describe the similar derivations of the distribution of each component, $f_{x,y,z}(V_{x,y,z})$.

The weight $g(V)$ comes as the density of states from the change of variables of the gyrophase angle $\phi$ to speed $V$. The conservation of the “number of states”: $g(V)dV = g_\phi(\phi)d\phi$, leads to the expression of the weight $g(V)$. Indeed, once we derive the function $V(\phi)$ that expresses the change of variables between PUI speed and gyrophase angle, then, the weight $g(V)$ comes out as $g(V)dV = g_\phi(\phi) / V'(\phi)$; again, there is an angular equidistribution of the gyrophase, $g_\phi(\phi) = 1 / 2\pi$.

In Appendix B we show in detail that

$$g(V) = \frac{1}{\frac{1}{2}\pi V_{\max} \cdot \sqrt{1 - (V / V_{\max})^2}}, \text{ with } V_{\max} \equiv 2V_{\mathrm{sw}} \sin\vartheta, \tag{8}$$

thus, the local distribution of a ring is

$$f_R(V,\vartheta) = \frac{\Theta[V_{\max}(\vartheta) - V]}{\frac{1}{2}\pi V_{\max}(\vartheta) \cdot \sqrt{1 - [V / V_{\max}(\vartheta)]^2}} \text{ , with } \int_0^{\infty} f_R(V,\vartheta) dV = 1 . \tag{9}$$

It is convenient to change the angular dependence to $c \equiv \cos\vartheta$. Then, the ring distribution becomes

$$f_R(V,c)dV = \frac{\Theta\left[\sqrt{1 - \frac{1}{4}(V / V_{\mathrm{sw}})^2} - |c|\right]}{\pi V_{\mathrm{sw}} \cdot \sqrt{1 - \frac{1}{4}(V / V_{\mathrm{sw}})^2 - c^2}} dV \ , \tag{10}$$

or using the ratio $w$ of PUI over solar wind speeds,

$$f_R(w,c) = \frac{\Theta\left(\sqrt{1 - \frac{1}{4}w^2} - |c|\right)}{\pi\sqrt{1 - \frac{1}{4}w^2 - c^2}} \text{ , with } w \equiv V / V_{\mathrm{sw}} \ . \tag{11}$$

Any ring is described by this distribution; e.g., the ring at the mean field direction $c = c_{\mathrm{m}}$ is described by

$$f_R(w,c_{\mathrm{m}}) = \frac{\Theta\left(\sqrt{1 - \frac{1}{4}w^2} - |c_{\mathrm{m}}|\right)}{\pi\sqrt{1 - \frac{1}{4}w^2 - {c_{\mathrm{m}}}^2}} \ . \tag{12}$$

The speed boundaries change accordingly to keep the value in the square root nonnegative, i.e., $1 - \frac{1}{4}w^2 - {c_{\mathrm{m}}}^2 \geq 0$ or $|c_{\mathrm{m}}| \leq \sqrt{1 - \frac{1}{4}w^2}$; this holds, except for the case where the mean field is parallel to the flow, i.e., $c_{\mathrm{m}} \sim 1$, thus speeds must be always zero, $w \sim 0$. Nonetheless, as the standard deviation increases, nonzero speeds are allowed even when the mean field is exactly parallel to the flow.

Next, we proceed to the derivation of distribution of each of the PUI velocity components. For the detailed derivations see Appendix B. For the full description of the PUI velocity we need to derive the components $V_{x,y}(\phi) = u_{x,y}(\phi)$, $V_z(\phi) = u_z(\phi) + V_{\mathrm{sw}}$, (since, $\vec{V}$ and $\vec{u}$ differ only at the $z$-component). We also need to define the inclination $\varphi$ of the plane spanned by the field and flow directions. The flow direction sets the $z$ axis, the $x$-axis lies in the plane spanned by the mean field and flow directions, and the $y$-axis follows from the orthonormal Cartesian system. We find

$$\begin{aligned}
& u_{\binom{x}{y}}(\phi) / V_{\mathrm{sw}} = -\sin\vartheta \cdot \left[ (1 + \cos\phi)\cos\vartheta \begin{pmatrix} \cos\varphi \\ \sin\varphi \end{pmatrix} + \sin\phi \begin{pmatrix} \sin\varphi \\ -\cos\varphi \end{pmatrix} \right] \\
& u_z(\phi) / V_{\mathrm{sw}} = -1 + \sin^2\vartheta \cdot (1 + \cos\phi) \ .
\end{aligned} \tag{13}$$

Moving to the heliospheric frame and expressing the velocities normalized to the solar wind speed, $w = V / V_{\mathrm{sw}}$, we have:

$$\begin{aligned}
& w_{\binom{x}{y}}(\phi) = -\sin\vartheta \cdot \left[ (1 + \cos\phi)\cos\vartheta \begin{pmatrix} \cos\varphi \\ \sin\varphi \end{pmatrix} + \sin\phi \begin{pmatrix} \sin\varphi \\ -\cos\varphi \end{pmatrix} \right] , \\
& w_z(\phi) = \sin^2\vartheta (1 + \cos\phi) = 2\sin^2\vartheta \cos^2(\tfrac{1}{2}\phi) .
\end{aligned} \tag{14}$$

The speed in the ($xy$) plane is independent on the angle $\varphi$,

$$w_{xy}(\phi) = \sin\vartheta \cdot \sqrt{(1+\cos\phi)^2 \cos^2\vartheta + \sin^2\phi} = 2\sin\vartheta\cos(\tfrac{1}{2}\phi) \cdot \sqrt{1-\sin^2\vartheta\cos^2(\tfrac{1}{2}\phi)} \,. \tag{15}$$

Combining $w_z(\phi)$ and $w_{xy}(\phi)$, we find $w(\phi)^2 = w_{xy}(\phi)^2 + w_z(\phi)^2 = 2w_z(\phi)$, which is the characteristic equation of the PUI ring equation, $\left|\vec{V} - \vec{V}_{\text{sw}}\right| = V_{\text{sw}}$ or $\left|\vec{w} - \hat{z}\right| = 1$. We also write the gyrophase relation for the normalized speed,

$$w(\phi) = 2\sin\vartheta\sqrt{\tfrac{1}{2}(1+\cos\phi)} = 2\sin\vartheta\cos(\tfrac{1}{2}\phi) \,. \tag{16}$$

Using the previously derived velocity expressions in terms of gyrophase, we construct the distribution functions of each component, $f_{x,y,z}(w_{x,y,z})$, and of the speed in the plane perpendicular to the flow, $f_{xy}(w_{xy})$, similar to the derivation of the distribution of the speeds, $f(w)$. The expressions are shown in Table 1. The theta (Heaviside) functions show the boundaries of the distributed variable.

**Table 1.** Distributions of PUI velocity components

| Variable component | Distribution |
| --- | --- |
| Speed on the *x*-axis, that is, the direction perpendicular to the flow and in the plane that includes the flow and the mean field | $f_x(w_x) = \dfrac{\Theta\left(\sin\vartheta\sqrt{\cos^2\vartheta\cos^2\varphi + \sin^2\varphi} - \left\lvert\sin\vartheta\cos\vartheta\cos\varphi + w_x\right\rvert\right)}{\pi\sqrt{\sin^2\vartheta(\cos^2\vartheta\cos^2\varphi + \sin^2\varphi) - (w_x + \sin\vartheta\cos\vartheta\cos\varphi)^2}}$ |
| Speed on the y-axis, that is, the direction perpendicular to the plane that includes the flow and the mean field | $f_y(w_y) = \dfrac{\Theta\left(\sin\vartheta\sqrt{\cos^2\vartheta\sin^2\varphi + \cos^2\varphi} - \left\lvert\sin\vartheta\cos\vartheta\sin\varphi + w_y\right\rvert\right)}{\pi\sqrt{\sin^2\vartheta(\cos^2\vartheta\sin^2\varphi + \cos^2\varphi) - (w_x + \sin\vartheta\cos\vartheta\sin\varphi)^2}}$ |
| Speed on the flow direction | $f_z(w_z) = \dfrac{\Theta\left(\sin^2\vartheta - \frac{1}{2}w_z\right)\Theta\left(w_z\right)}{\pi\sqrt{w_z(2\sin^2\vartheta - w_z)}}$ |
| Speed in plane perpendicular to flow, | $f_{xy}(w_{xy}) = \dfrac{\Theta\left(\sin\vartheta - \left\lvert w_{xy}\right\rvert\right)}{\pi\sqrt{\sin^2\vartheta - {w_{xy}}^2}}$ |
| Total speed | $f(w) = \dfrac{\Theta\left(\sin\vartheta - \frac{1}{2}w\right)}{\pi\sqrt{\sin^2\vartheta - \frac{1}{4}w^2}}$ |
| Differential intensity | $j(\varepsilon) \propto f(w = \sqrt{\varepsilon}) = \dfrac{\Theta\left(\sin\vartheta - \varepsilon\right)}{\pi\sqrt{\sin^2\vartheta - \varepsilon}}$ |

Finally, we derive the PUI differential intensity. The phase space velocity distribution is

$$f(\vec{w}) = \int_{0}^{2\pi} \delta[\vec{w} - \vec{w}(\phi)] d\phi \ . \tag{17}$$

The velocity distribution is actually a distribution with both speed and angular dependences, $f(w,\Omega)$, and the same holds for the differential intensity (also known in the literature as flux), $j_{\Omega}(w,\Omega) \propto w^2 f(w,\Omega)$. Here we demonstrate the omni-directional flux, $j = \int_{all\,\Omega} j_{\Omega}(w,\Omega) d\Omega$, written in the convenient form of $\int_{0}^{\infty} w f(\vec{w}) \delta(\varepsilon - \frac{1}{2} m w^2) d^3 w$; Switching the two integrals,

$$j(\varepsilon) \propto \int_{0}^{2\pi} \delta(\varepsilon - \tfrac{1}{2} m w^2) \left\{ \int_{0}^{\infty} w \delta[\vec{w} - \vec{w}(\phi)] d^3 w \right\} d\phi \ , \tag{18}$$

where we used the identity $\int_{0}^{\infty} g(w) \delta(\vec{w} - \vec{A}) d^3 w = g(A)$. Then, the correction of Jacobian leads to the omnidirectional flux, which has the same expression as the magnitude speed distribution,

$$j(\varepsilon) \propto \int_{0}^{2\pi} \delta(\varepsilon - \tfrac{1}{2} m w^2) w(\phi) d\phi \propto \frac{1}{\left. w'(\phi) \right|_{w(\phi)^2 = 2\varepsilon/m}} \propto \frac{1}{\sqrt{\sin^2 \vartheta - \varepsilon}} \propto f(\varepsilon = \tfrac{1}{2} m w^2) . \tag{19}$$

In Figure 5, we plot the ring distribution of velocity components or magnitude, $f_{xy}(w_{xy})$, $f_z(w_z)$, and $f(w)$, for different values of $c = \cos \vartheta$. We observe that the distribution shrinks as $c$ tends to 1, or as the magnetic field becomes more parallel to the solar wind flow. This behavior is expected as the newly ionized particles are “picked up” by the solar wind electric field that accelerates them perpendicular to the local magnetic field, forming a ring in velocity space centered around the solar wind frame. When the magnetic field is exactly perpendicular to the solar wind flow, this convective electric field is maximized, producing a strong perpendicular acceleration and a well-defined ring. As the magnetic field becomes increasingly parallel to the solar wind flow, the convective electric field diminishes. With less perpendicular acceleration, freshly created ions no longer gain the full characteristic gyration speed needed to populate a ring. Instead, their velocity distribution becomes more field-aligned and beam-like, leading to a reduction or disappearance of the ring feature.

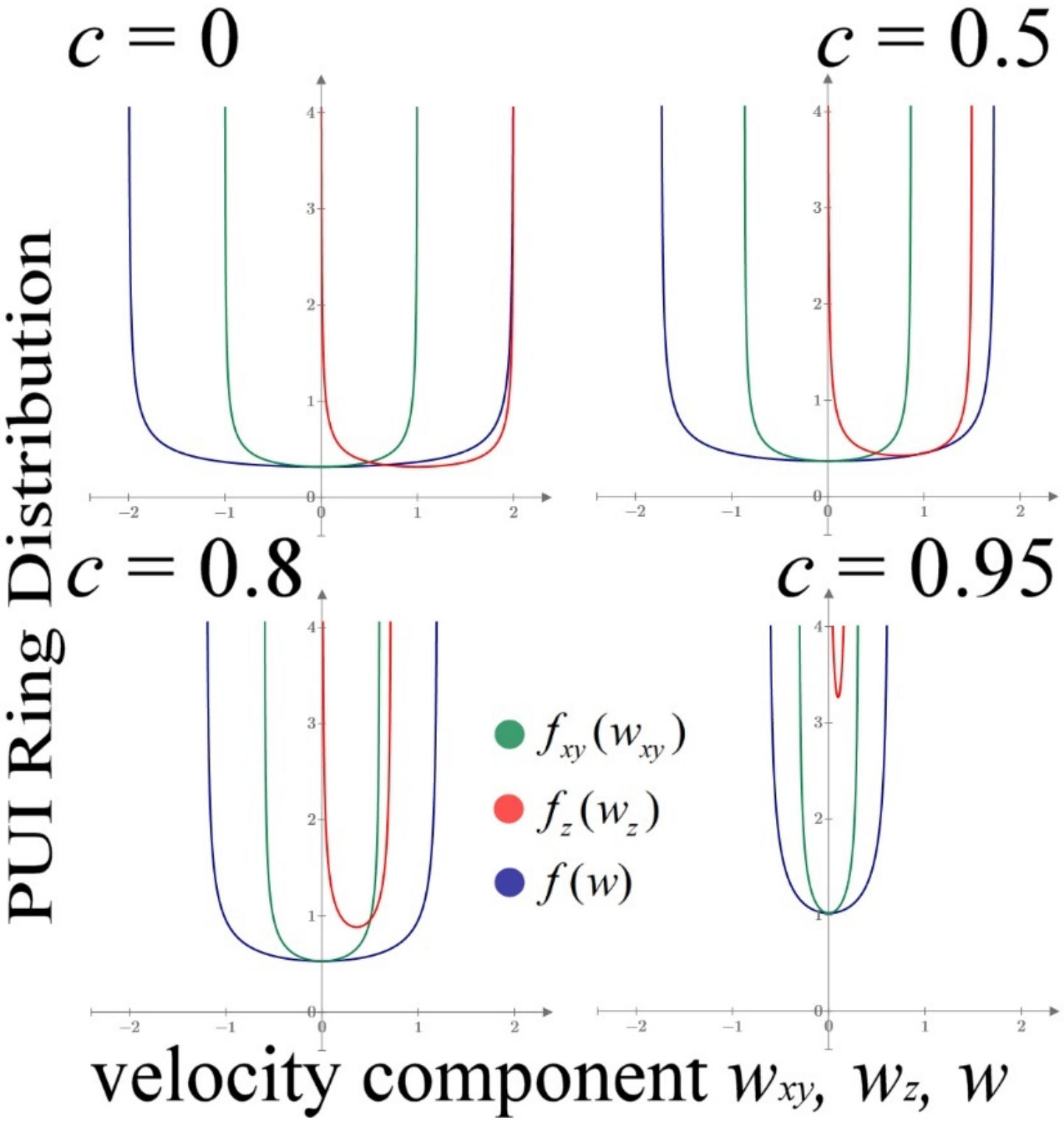

**Figure 5.** PUI velocity distribution function along a ring. In particular, we plot the distribution of velocity components and magnitude, $f_{xy}(w_{xy})$ (green), $f_z(w_z)$ (red), and $f(w)$ (blue), for four different values of $c = \cos\vartheta$.

## 5. The local PUI speed distribution – superposition of rings

The ring distributions are distinguished from each other by the orientation of their respective magnetic fields. This is determined by their polar angle $\vartheta$ of the fluctuating magnetic field direction, measured from the solar wind flow direction, at any given time. The superposition of all rings needs to consider the ensemble of all the rings that differ by this angular dependence, the cosine $c \equiv \cos\vartheta$; the impact of this superposition is to accumulate the effect of each ring on the ensemble, by integrating over the angular dependence $\vartheta$.

Here we work with the speed distribution, but one can repeat the procedure with any of the velocity components in Table 1. In order to find the superposition of all the ring distributions, $f_{\mathrm{R}}(w,c)$, we integrate over the angular dependence of the product of distributions, $f_{\vartheta}(c;c_{\mathrm{b}})f_{\mathrm{R}}(w,c)$ ; (note: the ring distribution is denoted with the subscript “R” to distinguish it from the superposed ring distribution). This leads to the local speed distribution of newly born PUIs, that assembles the contributions of the whole distribution of magnetic field fluctuations, replacing the traditional ring distribution,

$$f(w;c_{\rm b}) = \int_{-1}^{1} f_{\vartheta}(c;c_{\rm b}) f_{\rm R}(w,c)\, dc = \frac{1}{\pi} \int_{-\sqrt{1-\frac{1}{4}w^2}}^{+\sqrt{1-\frac{1}{4}w^2}} \frac{f_{\vartheta}(c;c_{\rm b})\, dc}{\sqrt{1-\frac{1}{4}w^2-c^2}} \quad , \tag{20}$$

with the respective energy distribution given by

$$f_E(\varepsilon;c_{\rm b}) = \tfrac{1}{2} \varepsilon_{\rm sw}{}^{-\frac{1}{2}} \cdot f(w=\sqrt{\varepsilon/\varepsilon_{\rm sw}};c_{\rm b})\varepsilon^{-\frac{1}{2}} \text{ , with } \varepsilon_{\rm sw} = \tfrac{1}{2} m V_{\rm sw}^2, \tag{21}$$

and normalizations

$$\int_{0}^{2} f(w;c_{\rm b})\,dw = 1 \text{ and } \int_{0}^{4} f_E(\varepsilon;c_{\rm b})\,d\varepsilon = 1. \tag{22}$$

The single ring distribution is restored as the standard deviation of the fluctuating field distribution tends to zero; then, the angular distribution of the ensemble of rings becomes a delta function, indicating the existence of just one ring, at the direction of the mean field, $f_{\vartheta}(c;c_{\rm b})\big|_{\sigma\to 0} = \delta(c-c_{\rm b})$. Therefore, the superposition speed distribution $f(w;c_{\rm b})$ reduces to the well-known, single ring distribution $f_{\rm R}(w,\vartheta_{\rm b})$:

$$f(w;c_{\rm b})\big|_{\sigma\to 0} = \frac{1}{\pi} \int_{-\sqrt{1-\frac{1}{4}w^2}}^{+\sqrt{1-\frac{1}{4}w^2}} \frac{f_{\vartheta}(c;c_{\rm b})\big|_{\sigma\to 0}\, dc}{\pi\sqrt{1-\frac{1}{4}w^2-c^2}} = \int_{-\sqrt{1-\frac{1}{4}w^2}}^{+\sqrt{1-\frac{1}{4}w^2}} \frac{\delta(c-c_{\rm b})\, dc}{\pi\sqrt{1-\frac{1}{4}w^2-c^2}} = \frac{1}{\pi\sqrt{1-\frac{1}{4}w^2-c_{\rm b}{}^2}} = f_{\rm R}(w,c_{\rm b}) \; . \tag{23}$$

Figure 6 shows the superposition of the PUI speed distribution for different values of $\sigma_{\ln B}$, kappa, and cosine $c_{\rm b}$ of the polar angle of the mean field (as in Figure 2). We observe that the distributions become closer to delta functions as the standard deviation decreases. The distribution is defined within the interval $0 \le w \le 2$ and becomes exactly zero anywhere outside that interval. The local maximum of the distribution shifts from $w=0$ to $w=2$ as $c_{\rm b}$ decreases. The distribution of the fluctuating magnetic field peaks at the mean field. Thus, the local maximum of the superposed-ring distribution is near the speed cutoff $w_{\max} \equiv 2\sin\vartheta_{\rm b}$ corresponding to the mean field; deviations from this simple expression increase as the standard deviation become larger (of the order of $\sigma_{\rm lnB}$ ~0.5 or larger). Of particular interest is the case of $c_{\rm b} = 1$. This corresponds to no production of newly born PUIs from the mean magnetic field, which in this case is parallel to the solar wind flow. Thus, per the prior model, there would be no ring distribution about the mean field; in contrast, through the superposition of rings, the ensemble of the magnetic fluctuations around the ineffective mean field still produces a superposition of pickup ring distributions.

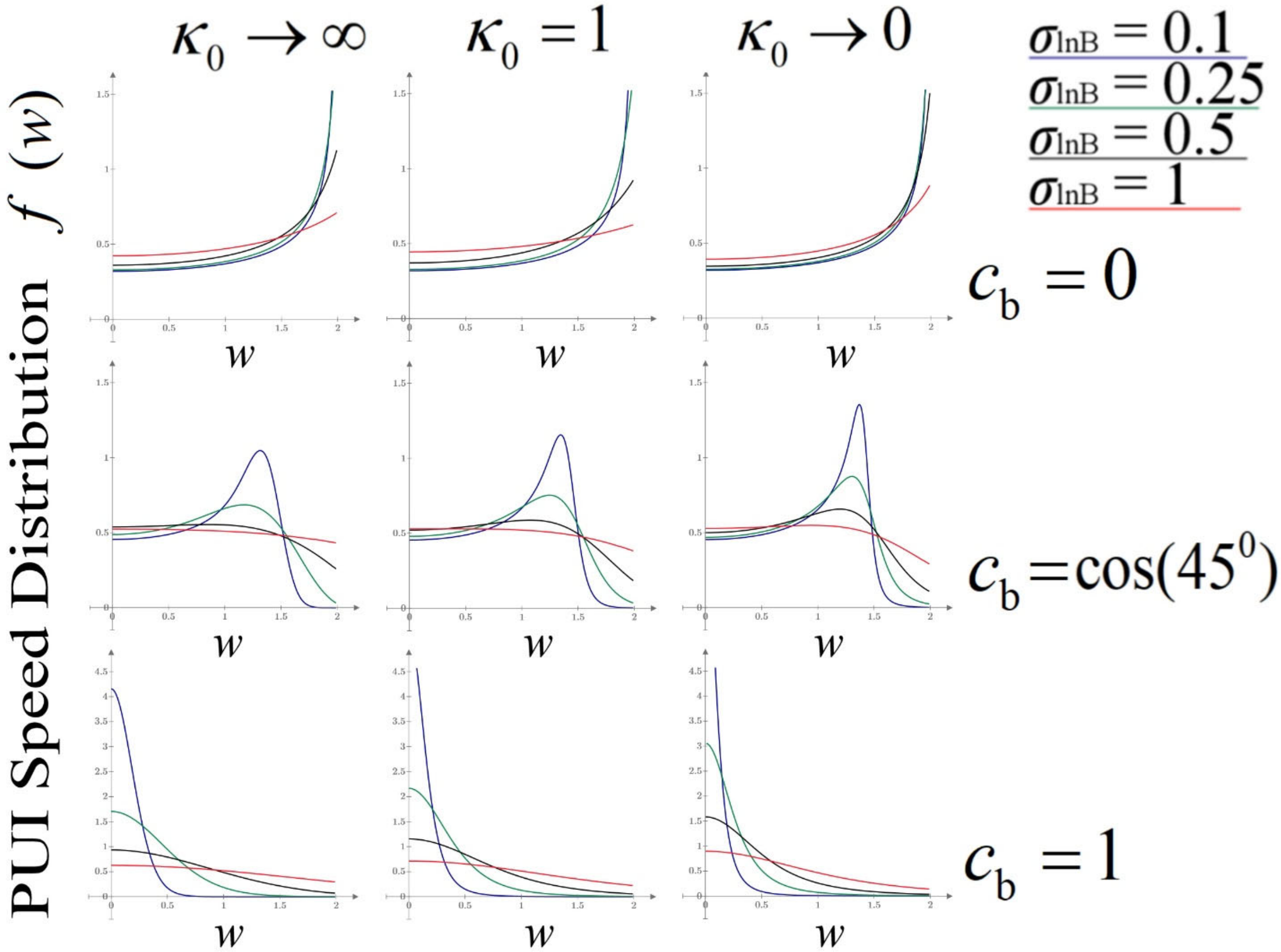

**Figure 6.** Superposition of PUI speed distribution. Similar to the angular distributions plotted in Figure 2. Each panel plots four different values of $\sigma_{\ln B}$, 0.1 (blue), 0.25 (green), 0.5 (black), and 1 (red); the three columns show panels with three different kappa $\kappa_0$; the three rows show panels with three different values of $c_b \equiv \cos \vartheta_b$. Note that all distributions exhibit a sharp cutoff at $w=2$, i.e., the values of the distributions drop discontinuously to zero at $w = 2$ and stay at zero for any $w > 2$. The distribution is consistent with its statistical measure, because the cumulative distribution in the interval from 0 to 2 is exactly equal to 1.

## 6. Pitch-Angle Scattering: Angular diffusion of the initial ring distributions

Once a new PUI is created, it is born into a ring distribution in the solar-wind frame. The ring distribution is unstable and excites mainly Alfvén / ion-cyclotron waves, which then scatter the ions in pitch-angle. This is caused by the existence of (a) strong temperature anisotropy; (b) large positive gradient in the perpendicular velocity component $\partial f / \partial u_\perp > 0$, and (c) significant free energy, available to be released by an instability. These features lead to an inherently unstable PUI distribution, even in a perfectly uniform background plasma. The associated decay timescale is proportional to the parallel mean free path ~0.1 au (e.g., L. Saul et al. 2007). Such relaxation processes are commonly analyzed in terms of pitch-angle distributions of particles relative to the magnetic field (e.g., G. Nicolaou et al. 2018, 2020). At the other extreme, a kappa distribution minimizes entropy production under the constraints and is (linearly) stable.

Any distribution that is not kappa typically contains extra, extractable energy. Energy stored in deviations of the distribution function from a kappa distribution can be potentially converted into wave energy.

Away from these two extremes are distributions broader than the delta function that describes initial rings and narrower than the kappa distributions that describe thermal equilibrium. Indeed, if the ring distribution were just broader (e.g., a Gaussian centered near $u_{\mathrm{sw}}$ instead of a delta function shell), pitch-angle diffusion still occurs, but the linear growth rate of Alfvén / ion-cyclotron instabilities is reduced, and the system can move more quickly to marginal stability or even become stable if the distribution is sufficiently smooth. The key control parameter is the value (sign and magnitude) of the velocity space gradient at the resonant location. For a less steep velocity gradient, the rate at which waves are driven unstable decreases, the waves reach lower saturation amplitudes, and the pitch-angle scattering becomes slower and is less isotropized.

We show this behavior analytically as follows. The scattering is realized as diffusion over the pitch-angles and expressed via the diffusion equation $\partial_t f(c,t) = \partial_c \left( D_{cc} \partial_c \right) f(c,t)$, with $c \equiv \cos\vartheta$. Then, the initial distribution is expanded as a series over the eigenfunctions, $\phi_n(c)$ that solve the positional part of the diffusion equation, $\left[ \partial_c \left( D_{cc} \partial_c \right) \right] \phi_n(c) = -\lambda_n \cdot \phi_n(c)$ (with $\lambda_n > 0$), as they form an orthonormal basis, $f(c,0) = \sum_{n=0} A_n \phi_n(c)$, and $f(c,t) = \sum_{n=0} A_n \phi_n(c) e^{-\lambda_n t}$, with coefficients $A_n = \int_{-1}^{1} f(c,0) \phi_n(c) \, dc$.

First, for the case of a near constant diffusion coefficient, $\partial_c D_{cc} \sim 0$. Then, $\phi_n(c) = \cos\left[ \frac{1}{2} n\pi (c+1) \right]$. For a single ring, the distribution involves a delta function, $f(c,0) \propto \delta(c - c_{\mathrm{b}})$. In this case, all the coefficients are significant: $A_n = \cos\left[ \frac{1}{2} n\pi (c_{\mathrm{b}} + 1) \right]$; hence, $\left| A_n \right| \sim O(1)$ for $n \geq 0$ (i.e., for all $n$). In contrast, the superposing ring distributions are smooth and broad, leading to small higher-order coefficients $A_n$. In particular, we have $f(c,t) = A_0 + \sum_{n=1} A_n \phi_n(c) \cdot e^{-D_{cc} (\frac{1}{2} n\pi)^2 \cdot t}$, and integrating by parts, we find finite first-order coefficients $\left| A_0 \right| \leq \frac{1}{2} \int_{-1}^{1} f(c,0) \, dc \sim O(1)$ and $A_1 \leq \int_{-1}^{1} f(c,0) \cos[\frac{1}{2} \pi (c+1)] \, dc \sim O(1)$, but small higher-order ones, $\left| A_n \right| \leq n^{-1} \cdot \frac{2}{\pi} \int_{-1}^{1} f(c,0) \cos\left[ \frac{1}{2} n\pi (c+1) \right] dc \sim O(n^{-1})$.

Next, we examine the case of an arbitrary nonconstant diffusion coefficient. Again, the coefficients drop dramatically with increasing $n$. As shown in Appendix B, $\left| A_n \right| \leq const. \cdot n^{-2}$ for any $n \geq 1$. As an example of a nonconstant diffusion coefficient is the typical expression of $D_{cc} = D \cdot (1 - \mu^2)$. Then, the eigenfunctions are given by the orthonormal basis of Legendre polynomials $\phi_n(\mu) = P_n(\mu)$, with eigenvalues $\lambda_n = n(n+1)$ (e.g., M. Abramowitz & I.A. Stegun 1972). The derivative of Legendre polynomials is $\left| P_n'(c) \right| \propto n$ or $\lambda_n \to n^2$. Consequently, high-$n$ modes are initially tiny, decay almost instantly, and thus do not matter dynamically. Distributions that are already nearly smooth in pitch angle, undergo little scattering, are only weakly unstable, and their evolution through scattering is slow and self-limiting. Therefore, many superposed ring distributions are already close to being stable. Because their velocity space gradients are small, the self-generated instability is weak, the resulting time evolving diffused distributions change only slowly and mildly, as demonstrated in Figure 7.

The diffusion is implemented in the local speed distribution, as follows: The product of the angular distribution with the ring distribution is a function of $c = \cos\vartheta$, noted with $F_t(c; w, t = 0)$. When this is integrated over $-1 \le c \le +1$, we end up with the speed distribution at zero diffusion $t = 0$, $f(w; t = 0)$. These distributions are plotted in Figure 6. Then, we derive the evolved function $F_t(c; w, t)$, by solving the diffusion equation, and integrate it again to derive the speed distribution $f(w; t)$. In particular, for t=0, we have

$$f(w; t = 0) = \int_{-1}^{+1} F_t(c; w, t = 0)\, dc \text{, with } F_t(c; w, t = 0) = \frac{\Theta\left(\sqrt{1 - \frac{1}{4} w^2} - |c|\right)}{\pi \sqrt{1 - \frac{1}{4} w^2 - c^2}} \cdot \left[ \int_0^{2\pi} \int_0^{\infty} f_B(b, c, \varphi; c_{\mathrm{b}}) b^2 db\, d\varphi \right]. \tag{24}$$

Then, for the next time steps, $t > 0$, we derive

$$f(w; t) = \int_{-1}^{+1} F_t(c; w, t)\, dc \text{, with } F_t(c; w, t) = \sum_{n=0}^{\infty} A_n(w) P_n(c) \cdot e^{-n(n+1)t/\tau} \text{ ,} \tag{25}$$

where each Legendre mode decays as $e^{-n(n+1)t/\tau}$ with $\tau \equiv 1 / D_{cc}$; thus, small time scales $\tau$ lead to fast scattering and rapid isotropization; alternately, large $\tau$ produces slow scattering and weak evolution. The coefficients $A_n$ can be determined by:

$$F_t(c; w, t = 0) = \sum_{n=0}^{\infty} A_n(w) P_n(c) \text{ , or } A_n = \int_{-1}^{1} F_t(c; w, t = 0) P_n(c)\, dc \text{ .} \tag{26}$$

Figure 7 plots the time steps $t / \tau$ = 0, 0.5, 1, and 2, for the four values of $\sigma_{\ln B}$ = 0.1, 0.25, 0.5, and 1 (same as in Figures 2 and 6). We observe that the diffusion is more effective for smaller standard deviation $\sigma_{\ln B}$, recovering the known modeling of a delta function over the mean field when $\sigma_{\ln B} \to 0$. Therefore, the diffusion becomes less effective as the standard deviation $\sigma_{\mathrm{lnB}}$ is larger, verifying our previous analytical outcome that large standard deviations have insignificant pitch-angle scattering.

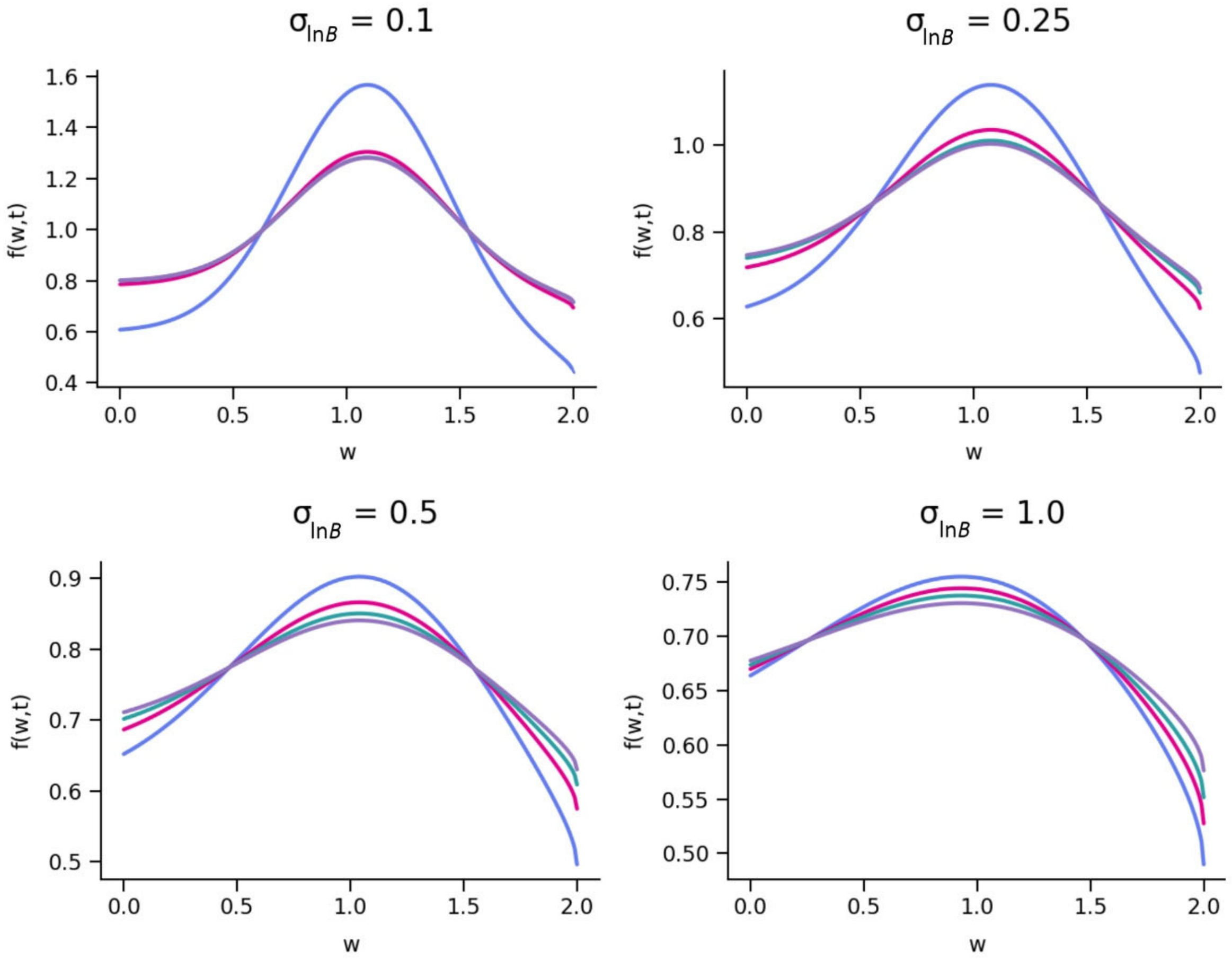

**Figure 7.** Pitch-angle scattering of the superposition of PUI ring distributions. We plot the time steps $t / \tau = 0$ (blue), 0.5 (red), 1 (green), and 2 (grey), for the four values of $\sigma_{\ln B}$ = (a) 0.1, (b) 0.25, (c) 0.5, and (d) 1 (same as in Figures 2 and 6). (For the demonstration of the diffusion, we set $\tau=1/D_{cc}=1$.) Similar to Figure 6, all distributions exhibit a cutoff at $w=2$, but the diffusion process creates a rollover the cutoff boundary; nevertheless, the distribution still drops discontinuously at $w=2$ while the cumulative distribution in the interval from 0 to 2 is exactly equal to 1.

## 7. The total distribution: contributions from all positions

In order to construct their transport equation, we recall that newly born PUIs are produced locally on a streamline during time $dt = dr / V_{\mathrm{sw}}$. On that streamline, the flow does not exhibit spherical symmetry, so the continuity equation cannot be reduced to its spherically symmetric form and we need to count particles by where they were created, i.e.,

$$\frac{d}{dr}\left[V_{\mathrm{sw}}(r) n_{\mathrm{pui}}^{\mathrm{new}}(r)\right] = S(r), \tag{27}$$

while the transport equation must also include the variation of speed,

$$\frac{d}{dr} n_{\mathrm{pui}}^{\mathrm{new}}(r) = S(r) / V_{\mathrm{sw}}(r) - n_{\mathrm{pui}}^{\mathrm{new}}(r) \frac{d}{dr} \ln V_{\mathrm{sw}}(r). \tag{28}$$

However, only the source term $S(r)/V_{\mathrm{sw}}(r)$ represents true particle injection, while the term $n_{\mathrm{pui}}^{\mathrm{new}}(r)\,d\ln V_{\mathrm{sw}}(r)/dr$ merely redistributes already existing particles, so we exclude it from the production (source) contribution to the velocity distribution. Thus,

$$dn_{\mathrm{pui}}^{\mathrm{new}}(r) = [S(r)/V_{\mathrm{sw}}(r)]dr\,, \tag{29}$$

where we recall that the local PUI production rate, $S(r)$, is given again by the production through the ionization process,

$$S(r) = \nu_1 \cdot n_{\mathrm{H},\infty} \cdot r^{-2} e^{-\lambda/r}\,, \tag{30}$$

where $\nu_i(r) = \nu_1 \cdot r^{-2}$ is the ionization rate at distance $r$ (in au) and $\nu_1$ at 1 au. Hence,

$$dn_{\mathrm{pui}}^{\mathrm{new}}(r) = \nu_1 \cdot n_{\mathrm{H},\infty} \cdot \frac{r^{-2} e^{-\lambda/r}}{V_{\mathrm{sw}}(r)} dr\,. \tag{31}$$

The total distribution involves the integration of the flux associated with the local velocity distribution. For the case of omni-directional flux this is proportional to the speed distribution. The integration applies to all the PUIs produced along the streamline of the solar wind flow (that is, the radial direction $r$), from the solar radius $R_{\mathrm{s}}$ out to the point of observation, $R$. Thus, we obtain

$$f_{v,\mathrm{tot}}(w;R) = \int\limits_{R_{\mathrm{S}}}^{R} f\left[w \cdot C(r); c_{\mathrm{b}}(r)\right] dn_{\mathrm{pui}}^{\mathrm{new}}(r)\,. \tag{32}$$

The term $C(r) \equiv \left(r/R\right)^{\frac{1}{\alpha}}$ represents the polytropic cooling of PUIs (generalizing adiabatic cooling). As described above, PUIs are convected outward with the solar wind through the heliosphere and undergo this polytropic cooling as a consequence of the large–scale expansion of the background plasma. As the solar wind flows radially outward, its divergence causes a systematic reduction in the particle energy in the plasma frame, which for PUIs—typically born with suprathermal energies from ionized interstellar neutrals—leads to a gradual steepening of their velocity distribution. This process can be captured by a power-law scaling of the particle speed (or equivalently, energy) with heliocentric distance, often expressed as $\left(r/R\right)^{\frac{1}{\alpha}}$, where $r$ is the local radial distance at the pickup point and the distance $R$ is at the point of observation (e.g., J.H. Chen et al. 2014. 2015; P. Swaczyna et al. 2020; G. Livadiotis et al. 2024b; D.J. McComas et al. 2025a). The parameter $\alpha$ encodes the polytropic cooling through the transportation of the distribution and reflects how efficiently the expanding flow converts the particle kinetic energy into bulk expansion work; for ideal adiabatic expansion without significant scattering, the cooling corresponds to conservation of the first adiabatic invariant in a weakening magnetic field. In practice, deviations from the ideal exponent arise due to heating of PUIs, but the term $\left(r/R\right)^{\frac{1}{\alpha}}$ remains a compact and widely used representation of the radial evolution of PUI energies in the heliosphere, also connected with the thermodynamics of PUIs (G. Livadiotis et al. 2024b).

After inserting the local density of newly born PUIs, $dn_{\text{pui}}^{\text{new}}(r)$, the PUI cooling term $(r/R)^{\frac{1}{\alpha}}$, and the radial dependence of the velocity profile (an approximation of Parker’s solution, E.N. Parker, 1958):

$$V_{\text{sw}}(r) \cong V_{\text{sw}}(R) \cdot \sqrt{\frac{\ln(r/R_{\text{S}})}{\ln(R/R_{\text{S}})}} \ , \tag{33}$$

we obtain

$$f_{v,\text{tot}}(w;R) = \nu_1 \cdot n_{\text{H},\infty} \sqrt{\ln(R/R_{\text{S}})} \cdot \int_{R_{\text{S}}}^{R} f\left[ w \cdot \left(\frac{r}{R}\right)^{\frac{1}{\alpha}} ; c_{\text{b}}(r) \right] \cdot \frac{r^{-2} e^{-\lambda/r}}{\sqrt{\ln(r/R_{\text{S}})}} dr \ . \tag{34}$$

Figure 8 shows the total distribution as observed at $R$=1 au. The plots are expressed as count rates $\propto w \cdot f_{v,\text{tot}}(w;R)$. The expression of $c_{\text{b}}(r)$ is taken from Parker’s spiral, $c_{\text{b}}(r) = 1/\sqrt{1+[\Omega \cdot r/V_{\text{sw}}(r)]^2}$, with $\Omega \sim 1.69\ 10^{-6}$ rad/s (for a typical Sun rotation period of about 27 days). We also use $\sigma_{\ln B}(r) \sim \sigma_{\ln B}$ (e.g., B. Bavassano et al. 1982; D.A. Roberts et al. 1990), and $\kappa_0(r) \sim \kappa_0$ (e.g., L.F. Burlaga & A.F. Vinas 2005) in the inner heliosphere. Note how the peak of the distribution shifts to larger energies as $\sigma_{\ln B}$ increases, and how the distribution becomes narrower with $\sigma_{\ln B}$ or $\kappa_0$ decreasing.

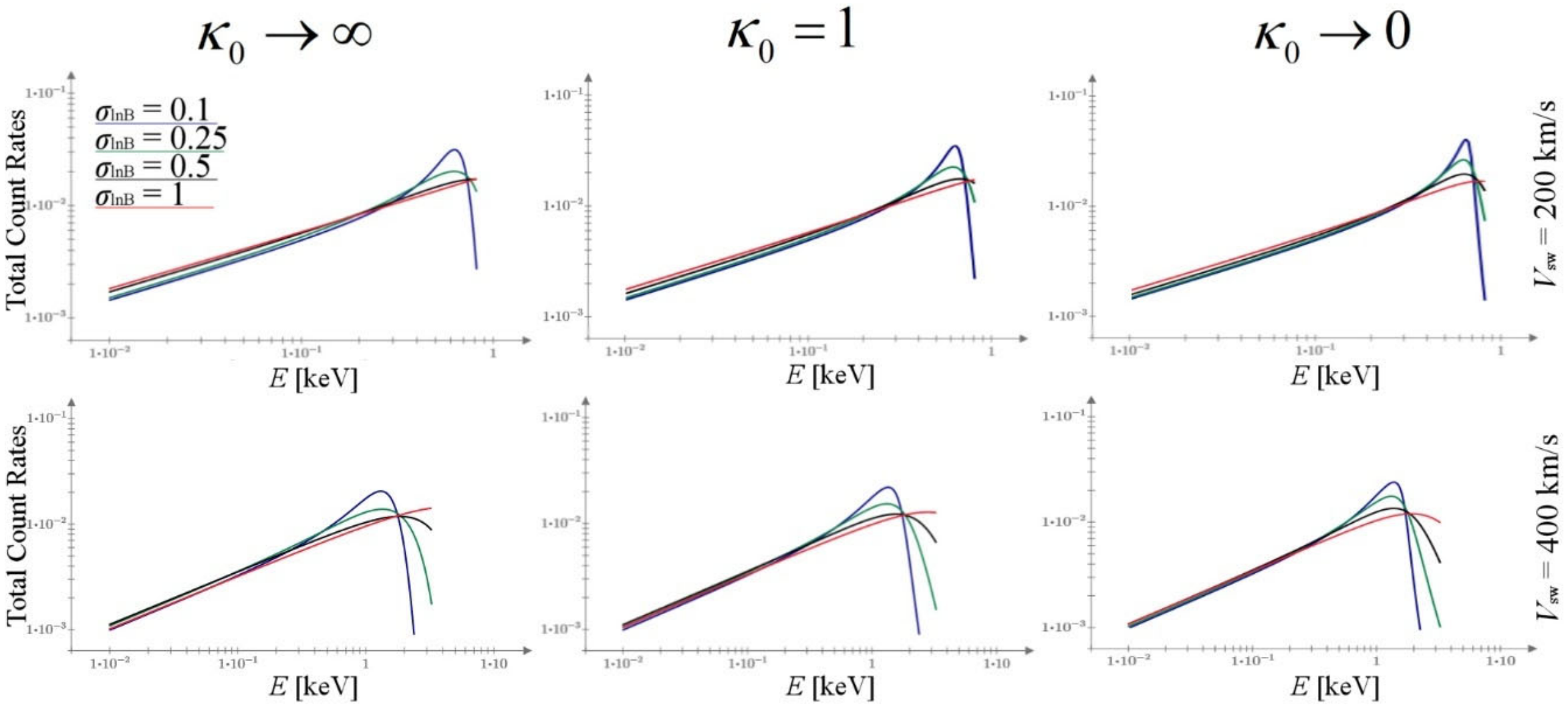

**Figure 8.** Total distribution of PUI superposition of rings, transported from all heliospheric distances to the point of observation at $R$=1 au. These are expressed in terms of count rates. We considered two different solar wind speeds $V_{\text{sw}}$ (1au) = 200 km/s and 400 km/s. Similar to Figure 2 and 6, each panel plots four different values of $\sigma_{\ln B}$, 0.1 (blue), 0.25 (green), 0.5 (black), and 1 (red), while the three columns show panels with three different kappa $\kappa_0$. Similar to Figure 7, all distributions exhibit a clear cutoff at speeds $2V_{\text{sw}}$ or the corresponding energies (0.834 keV for $V_{\text{sw}}$ = 200 km/s and 3.336 keV for $V_{\text{sw}}$ = 400 km/s); the exception of $\sigma_{\ln B}$ = 0.1 (blue) appears because all plots are restricted over the same count-rate range, from $10^{-3}$ and $10^{-1}$, to facilitate direct comparison between.

# 8. Discussion and conclusions

The paper introduced and examined the rapid formation of superposed-ring distributions arising from the ensemble of local magnetic-field fluctuations experienced by newly born PUIs. Earlier studies addressed the role of magnetic fluctuations for PUI isotropization, wave growth, turbulence evolution, and heliospheric heating, and their success provided important evidence that magnetic fluctuations play a fundamental role in PUI evolution. In contrast, here we focused on the direct velocity-space consequences of the fluctuating field directions themselves and derived the resulting superposed-ring distribution from first principles.

There are certain limitations with prior modeling of PUI rings generated only by the mean field: (a) Limited time available for evolution, where weak turbulence conditions lead to scattering rates insufficient for isotropization, leaving partially evolved or anisotropic distributions; (b) Oblique or quasi-parallel configurations of a highly variable magnetic field reduce the effectiveness of the convective electric field, leading to more beam-like or asymmetric initial distributions rather than well-defined rings; (c) Additional complexity arises from the highly variable solar wind environment and affects evolved ring distributions due to its weak stability; (d) if particles get “stuck” near 90° without further scattering, then hemispheres remain partially disconnected and isotropization times become much longer. As shown in this paper, these limitations are overcome with the natural superposition of the PUI ring distributions, since (a) the superposition is quite fast, with a time scale of the gyroperiod and fluctuations of the magnetic field direction, which are considerably shorter than the diffusion time scale for pitch-angle scattering; (b) the orientation of the mean magnetic field is not critical because all the other orientations around the field are also included; (c), the magnetic fluctuations represent a stable distribution, associated with thermodynamics and the central limit theorem, and (d) The superposition of rings takes into account and integrates all the possible directions of the fluctuating field, thus crossing the hemispheres for fluctuations with large angular deviation from the mean field.

We formulated the superposition of all the ring distributions, by integrating the angular dependence of each ring distribution over the angular distribution. For this, we derived analytically the expressions of the ring distributions for arbitrary orientation of the magnetic field, and the angular distribution associated with the magnetic field fluctuations around its mean value.

The ring distributions are distinguished from each other by the orientation of their respective instantaneous magnetic field. This is determined by their (polar) angle $\vartheta$ of the fluctuating magnetic field direction at any given time (as measured from the solar wind flow). The superposition of all rings means we consider the ensemble of all the rings together through their angular dependence.

The angular distribution was derived from the distribution of the magnetic field fluctuations around the mean field, integrated over the ensemble of magnitudes and keeping only the angular variable. Thus, this turns into an angular distribution, that is, to the marginalized full distribution of the vector field over its magnitude. It is stationary distribution, because it is associated with thermodynamics and the Central Limit Theorem, where physical quantities that arise from the sum of many random contributions tend to approach a Gaussian distribution when properly rescaled. However, if the underlying variables are strongly correlated, exhibit long-range interactions, or have heavy-tailed statistics, these assumptions break down. In such cases, the generalized $q$-Central Limit Theorem applies, which converges toward $q$-Gaussian distributions instead. These $q$-Gaussians are equivalent to the kappa distributions, which are more commonly used in space and astrophysical plasmas, via a simple transformation between parameters (e.g., $q=1+1/\kappa$, G. Livadiotis & D.J. McComas 2009), showing that the same universal behavior can be expressed in either nonextensive statistical or kappa distributed plasma-physics formalisms.

Finally, the local superposition of the velocity distribution of PUIs was integrated along the solar wind flow, from the near-Sun environment to a point of observation near 1 au. We also examined the effectiveness of the pitch-angle scattering on the superposition distributions. We find that diffusion is more important for small standard deviations, recovering the prior modeling of delta function over the mean field, when the standard deviation tends to zero. In contrast, the diffusion becomes less important when the standard deviation is larger, verifying that distributions with large standard deviations are no longer driven by pitch-angle scattering.

The superposed-ring model in its most generalized adaptation involves both superposition and pitch angle scattering. The basic model integrates the initial ring distributions over the distribution of magnetic-field orientations. In the generalized model, each ring first evolves under pitch-angle scattering, and the evolved distributions are then integrated over the same angular distribution.

The superposition stage proposed here should not be viewed as a replacement for the previously studied processes of scattering, isotropization, wave growth, or turbulence-driven heating. Rather, it precedes those processes and provides the velocity distribution upon which they subsequently act. In this sense, the present formulation is complementary to previous PUI evolution models and may be incorporated into future treatments of isotropization, turbulence transport, and heliospheric heating.

Thus, this paper has introduced an important contribution that is important for all magnetic field directions with respect to the solar wind flow, and especially critical when the mean field is more parallel to the flow, such as the early phase of the evolution of PUIs in the solar wind. Below we summarize the scheme of the main phases of the evolution of PUI distribution (see also Table 2 and Figure 9):

(i) *Pickup - generation of a ring distribution*: Neutral atoms become ionized, the newly born ions feel the Lorentz force, and are picked-up by the magnetic field forming the PUI ring distribution; this is true for the reasonable approximation that the field is stable over a gyro-period. The time scale is almost immediately, on the order of the time scale of a gyroperiod, that is, a couple of minutes in the solar wind near the Sun.

(ii) *Superposition state*: The ensemble of fluctuations of the magnetic field leads to an ensemble of ring distributions, averaged over the angular distribution originated from a kappa distribution that characterizes the field intermittency. Thus, the superposed-ring distribution forms through ensemble averaging over fluctuating magnetic-field directions. The timescale of this stage is of the order of the time needed for the solar wind to pass information from the turbulence correlation length that characterizes the magnetic fluctuations (the process is advected by the solar wind speed). This is about $10^6$-$10^7$ km, or of the order of 0.01 au, thus, the scale is typically a couple of hours. If the fluctuations were faster and comparable with the pickup scale of the first phase, then there would be no rings to ensemble; but for the gyroperiod to stay smaller than the mentioned correlation time, the magnetic field strength has to be larger than a lower threshold, $B >\sim 3 \cdot 10^{-3}\,\mathrm{nT}$. On the other hand, for the ring to be populated, the magnetic field strength obtains an upper threshold: $B <\sim 3 \cdot 10^{4}\,\mathrm{nT}$. Both the limits apply in the heliosphere.

(iii) *Pitch-angle scattering*: The cosine of the polar angle between the fluctuating magnetic field and the solar wind flow undergoes diffusion. This depends on turbulence level and wave growth rates, but typically, isotropization occurs over a few hours to a couple of days. However, the importance of this phase depends on the standard deviation of the kappa distribution of the magnetic fluctuations and has insignificant impact for its typical values ($\sigma_{\ln B} \sim 1$).

(iv) *Polytropic cooling*: Polytropic (or adiabatic) expansion of PUI distributions as they travel outward with the solar wind, leading to energy decrease in the solar wind frame as the distribution evolves toward lower velocities. The timescale is set by the convection and expansion rates, which typically operate over days in the inner heliosphere to months in the outer heliosphere.

(v) *Thermalization*: Mechanisms, such as stochastic acceleration and diffusion, thermalize PUIs into thermodynamic stationary states; once thermalized, the mature PUIs become part of the solar wind’s suprathermal or energetic particle populations described by kappa distributions. Thermalization time-scale is of the order of a year. This corresponds to the typical travel distance to the termination shock and therefore applies only to the earliest mature PUIs, since continual ionization continuously injects newly born PUIs. Those PUIs that remain only partially isotropized or thermalized upstream are expected to undergo substantial phase-space redistribution at the termination shock, where PUIs dominate the shock energetics and can be heated, scattered, reflected, or injected into higher-energy populations.

**Table 2. Summary of time scales of the evolution phases of the PUI distribution**

| Phase | Time-Scale | References |
| --- | --- | --- |
| Injection or Pickup | minutes | V.M. Vasyliunas & G.L. Siscoe 1976; M.A. Lee & W.-H. Ip 1987; P.A. Isenberg & M.A. Lee 1996; E.J. Zirnstein et al. 2022 |
| Superposition[1] | an hour | This paper |
| Pitch-angle scattering[2] | hours to days | L. Saul et al. 2007; Y. Huang et al. 2026 |
| Polytropic cooling | days to months | H.J. Fahr 2007; I. I., Baliukin et al. 2023; G. Livadiotis & D.J. McComas 2025a; G. Livadiotis et al. 2024b |
| Thermalization[3] | a year | R. Kallenbach et al. 2000; A. Mousavi et al. 2023; G. Livadiotis & D.J. McComas 2025a,b |

Notes: [1] The time scale of fluctuations, and thus, of the superposition, is the correlation time, that is, the turbulence correlation length (~0.01 au) over the solar wind speed (400 km/s), or about an hour. [2] Timescale is the parallel mean free path (~0.1 au) over the solar wind speed. [3] This corresponds to a typical distance to the termination shock, and only for the early mature PUIs (since PUIs are always being added and the clock keeps restarting). The partially unthermalized PUIs may be forced into thermalization when crossing the termination shock.

$$\boxed{\tau_{\text{gyro}} \sim \text{min} \ll \tau_{\text{superposition}} \sim \text{hour} \ll \tau_{\text{scatter}} \sim \text{day} \ll \tau_{\text{expansion}} \sim \text{month} \ll \tau_{\text{thermalization}} \sim \text{year}}$$

**Figure 9.** Overall hierarchy of timescales. This clear separation of time scales justifies treating phases as distinct physical stages in the modeling of the evolution of PUI distributions.

The developments of this paper are ready to be used in further theoretical analyses, and to be tested with new heliospheric observations from the Interstellar Mapping and Acceleration Probe (IMAP) mission (D.J. McComas et al. 2018; 2025c). These observations include detailed characterization of PUI distributions and their evolution. Among its 10 instruments, 1) the SWAPI (Solar Wind and Pickup Ion) instrument (J.S. Rankin et al. 2025) is specifically designed to measure PUIs and solar-wind ions with high temporal resolution (~1 min);2) The CoDICE (Compact Dual Ion Composition Experiment) instrument (S. Livi et al. 2026) measures PUI angular distributions and composition with somewhat lower time resolution, and 3) the MAG (Magnetometer) instrument (T.S. Horbury et al. 2026) measures magnetic field at high cadence (~ 64 samples / s). The combination of these measurements offers a unique opportunity to directly compare observed magnetic-field fluctuations with the corresponding evolution of PUI velocity distributions and to test the predictions of the superposed-ring formalism developed here.

The present work develops a theoretical description of the PUI velocity distribution produced directly by the ensemble of fluctuating magnetic-field directions. It does not attempt to model wave excitation, turbulence transport, or heliospheric heating. Rather, because the superposition develops on the turbulence-correlation timescale, which is typically much shorter than the characteristic timescale associated with pitch-angle diffusion, the resulting superposed-ring distribution becomes established before scattering and wave generation can substantially modify its structure. Consequently, the present theory is intended to provide the velocity-space distribution upon which subsequent scattering, wave-growth, transport, and heating processes act, rather than a replacement for models of those processes. A quantitative test of the theory will require both comparison with observations and incorporation of the resulting superposed-ring distributions into subsequent models of wave generation, turbulence transport, and heliospheric heating. In this way, the consequences of the present formalism can be evaluated within the broader context of PUI evolution and heliospheric plasma dynamics.

Future work should investigate how the superposed-ring distributions derived here influence subsequent stages of PUI evolution, including wave generation, pitch-angle scattering, turbulence evolution, and solar-wind heating. While previous studies focused primarily on the consequences of magnetic fluctuations for isotropization, energetics, turbulence transport, and heliospheric heating, the present work provides a velocity-distribution formalism describing their direct impact on the formation of PUI velocity distributions. Incorporating the superposed-ring distributions into existing turbulence-transport and heating models would provide a direct connection between the present theory and earlier transport and heating studies, while helping establish a more complete description of pickup-ion evolution throughout the heliosphere.

More fundamentally, the significance of this work extends beyond the derivation of the superposed-ring velocity distribution. It identifies magnetic-field intermittency as an active participant in the formation of PUI distributions, demonstrating that the fluctuating magnetic environment can shape the earliest stages of PUI evolution before classical scattering, transport, and heating processes become dominant. As such, *the theory provides a new physical perspective on the role of turbulence in the formation and evolution of PUIs throughout the heliosphere*.

## Appendix A. Angular Distribution: Integration over the azimuth

The kappa distribution of the magnetic field fluctuations, $\delta\vec{B} \equiv \vec{B} - \left\langle \vec{B} \right\rangle$, is given by

$$f(\delta\vec{B}) = (2\pi)^{-\frac{d}{2}} \sigma_B^{-d} \mathrm{A}_d(\kappa_0) \cdot \left[ 1 + \kappa_0^{-1} (2\sigma_B^2)^{-1} \delta\vec{B}^2 \right]^{-\kappa_0 - 1 - \frac{1}{2}d}, \quad \mathrm{A}_d(\kappa_0) = \frac{\Gamma(\kappa_0 + 1 + \frac{1}{2}d)}{\kappa_0^{\frac{d}{2}} \Gamma(\kappa_0 + 1)}, \tag{A1}$$

with the limiting case of MB distribution approached for $\kappa_0 \to \infty$,

$$f(\delta\vec{B}) = (2\pi)^{-\frac{1}{2}d} \sigma_B^{-d} e^{-(2\sigma_B^2)^{-1} \delta\vec{B}^2}, \tag{A2}$$

(see: L.Y. Khoo et al. 2025, and refs therein).

We use the fluctuating field values normalized to the mean field magnitude,

$$\sigma_{\ln B} \equiv \sigma_B / \left\langle B \right\rangle, \; b \equiv B / \left\langle B \right\rangle. \tag{A3}$$

Therefore, the distribution becomes (and for the 3D case)

$$f_B(b, U) = (2\pi)^{-\frac{3}{2}} \sigma_{\ln B}^{-3} \mathrm{A}_3(\kappa_0) \cdot \left[ 1 + \kappa_0^{-1} \cdot (2\sigma_{\ln B}^2)^{-1} \cdot (1 + b^2 - 2b \cdot U) \right]^{-\kappa_0 - \frac{5}{2}}, \tag{A4}$$

where

$$U \equiv \hat{B} \cdot \left\langle \hat{B} \right\rangle = \sin\vartheta \cos\varphi \sin\vartheta_{\mathrm{b}} + \cos\vartheta \cos\vartheta_{\mathrm{b}}, \tag{A5}$$

by setting the mean field on the *x-z* plane (without any loss of generality).

The integration on the azimuth is straightforward, leading to

$$\begin{aligned} & f_B(b, c) = (2\pi)^{-\frac{3}{2}} \sigma_{\ln B}^{-3} \mathrm{A}_3(\kappa_0) \cdot \left[ 1 + (2\kappa_0 \sigma_{\ln B}^2)^{-1} \cdot (1 + b^2 - 2c_{\mathrm{b}} b c) \right]^{-\kappa_0 - \frac{5}{2}} \\ & \times S(b, c)^{-\kappa_0 - \frac{5}{2}} \cdot {}_2F_1 \left[ -\kappa_0 - \tfrac{3}{2}, \kappa_0 + \tfrac{5}{2}, 1, \tfrac{1}{2} - \tfrac{1}{2} S(b, c)^{-1} \right], \end{aligned} \tag{A6a}$$

with

$$S(b, c) \equiv \sqrt{1 - 4b^2 (1 - c_{\mathrm{b}}^2)(1 - c^2)(2\kappa_0 \sigma_{\ln B}^2 + 1 + b^2 - 2c_{\mathrm{b}} b c)^{-2}} \tag{A6b}$$

Hence, the final angular distribution (of the cosine of the polar angle) is given by:

$$f_{\vartheta}(c \equiv \cos\vartheta) = \int_0^{\infty} f_B(b, c) b^2 db \;. \tag{A7}$$

## Appendix B. Ring Distribution

Here we derive the velocity distribution function of the PUIs on ring orbits around the magnetic field. At the instant of ionization and pick-up, we have the PUI velocity analyzed in components parallel $u_{\parallel} = -V_{\text{sw}} \cos\vartheta$ and perpendicular $u_{\perp} = V_{\text{sw}} \sin\vartheta$ to the instantaneous field. The ring orbit is expressed by rotation over the direction of $\hat{B}$ with gyrophase angle $\phi$, i.e., $\vec{u}(\phi) = u_{\parallel} \cdot \hat{B} + u_{\perp} \cdot (\cos\phi\, \hat{e}_x + \sin\phi\, \hat{e}_y)$, for a 2-dim orthonormal base on the ring plane, $\{\hat{e}_x, \hat{e}_y\}$. In particular, for the base $\{\hat{e}_x, \hat{e}_y\}$ lying in the plane perpendicular to $\hat{B}$, we choose $\hat{e}_x$ to be in the plane of $\hat{B}$ and $\hat{z}$; then, $\hat{e}_y$ is simply perpendicular to $\hat{z}$, completing a 3D orthonormal base $\{\hat{e}_x, \hat{e}_y, \hat{B}\}$. The transformation into the heliospheric frame involves adding the solar wind velocity, $\vec{V}_{\text{sw}} = V_{\text{sw}}\, \hat{z}$; thus,

$$\vec{V}(\phi) = \vec{u}(\phi) + \hat{z} = u_{\parallel} \cdot \hat{B} + u_{\perp} \cdot \cos\phi\, \hat{e}_x + u_{\perp} \cdot \sin\phi\, \hat{e}_y + \hat{z}\,. \tag{B1}$$

The magnitude of the PUI velocity in the heliospheric frame, expressed as a function of the gyrophase $\phi$, i.e., $V(\phi) = \left|\vec{V}(\phi)\right|$, is given by $V(\phi) = \sqrt{u^2(\phi) + V_{\text{sw}}^2 + 2V_{\text{sw}} u_z(\phi)}$, where the magnitude of $\vec{u}(\phi)$ is $u(\phi) = \left|\vec{u}(\phi)\right| = V_{\text{sw}}$. Then, we find the projection on the flow of the PUI velocity,

$$u_z(\phi) = \vec{u}(\phi) \cdot \hat{z} = u_{\parallel} \cdot (\hat{B} \cdot \hat{z}) + u_{\perp} \cdot [\cos\phi\,(\hat{e}_x \cdot \hat{z}) + \sin\phi\,(\hat{e}_y \cdot \hat{z})]\,, \tag{B2}$$

where the involved inner products are: $\hat{B} \cdot \hat{z} = \cos\vartheta$, $\hat{e}_x \cdot \hat{z} = \sin\vartheta$, and $\hat{e}_y \cdot \hat{z} = 0$; thus, $u_z(\phi) = u_{\parallel} \cos\vartheta + u_{\perp} \sin\vartheta \cos\phi = u_{\parallel} \cos\vartheta + u_{\perp} \sin\vartheta \cos\phi = V_{\text{sw}}(-\cos^2\vartheta + \sin^2\vartheta \cos\phi)$, or

$$u_z(\phi) = V_{\text{sw}} \cdot [-1 + \sin^2\vartheta (1 + \cos\phi)]\,. \tag{B3}$$

Therefore, the expression between the PUI speed and the gyrophase angle is

$$V(\phi) = \sqrt{2} V_{\text{sw}} \sin\vartheta \sqrt{1 + \cos\phi} \ \text{ or } \ V(\phi) = 2V_{\text{sw}} \sin\vartheta \cos(\tfrac{1}{2}\phi)\,, \tag{B4}$$

where, we find that the speed spans $0 \le V \le 2V_{\text{sw}} \sin\vartheta$, thus, the cut-off speed is $V_{\max} \equiv 2V_{\text{sw}} \sin\vartheta$.

Next, we find the weight $g(V)$. This is given by $g(V) = (2\pi)^{-1} \cdot \left[ \left| V'(\phi)\big|_{\sin(\frac{1}{2}\phi)>0} \right|^{-1} + \left| V'(\phi)\big|_{\sin(\frac{1}{2}\phi)<0} \right|^{-1} \right]$; we have $\left| V'(\phi)\big|_{\sin(\frac{1}{2}\phi)>0} \right| = \left| V'(\phi)\big|_{\sin(\frac{1}{2}\phi)<0} \right|$, thus $g(V) = \pi^{-1} \cdot \left| V'(\phi)\big|_{\sin(\frac{1}{2}\phi)>0} \right|^{-1}$. We write the PUI speed - gyrophase function as, $V(\phi) = V_{\max} \cdot \left|\cos(\tfrac{1}{2}\phi)\right|$, thus, $\left|V'(\phi)\right| = \tfrac{1}{2} V_{\max} \cdot \left|\sin(\tfrac{1}{2}\phi)\right| = \tfrac{1}{2} V_{\max} \cdot \sqrt{1 - \cos^2(\tfrac{1}{2}\phi)}$ or $\left|V'(\phi)\right| = \tfrac{1}{2} V_{\max} \cdot \sqrt{1 - (V / V_{\max})^2}$. Hence, we arrive at

$$g(V) = \frac{1}{\tfrac{1}{2}\pi\, V_{\max} \cdot \sqrt{1 - (V / V_{\max})^2}}\,, \tag{B5}$$

and the local distribution of a ring is

$$f_R(V,\vartheta) = \frac{\Theta[V_{\max}(\vartheta) - V]}{\frac{1}{2}\pi V_{\max}(\vartheta) \cdot \sqrt{1 - [V / V_{\max}(\vartheta)]^2}}, \text{ with } \int_0^{\infty} f_R(V,\vartheta) dV = 1. \tag{B6}$$

It is convenient to change the angular dependence to $c \equiv \cos\vartheta$. For this, we substitute $V_{\max} \equiv 2V_{\text{sw}} \sin\vartheta = 2V_{\text{sw}}\sqrt{1-c^2}$ (because $\sin\vartheta$ is always positive over $0 \le \vartheta \le \pi$), while the boundary becomes $|c| \le \sqrt{1 - \frac{1}{4}(V/V_{\text{sw}})^2}$. Hence, the ring distribution becomes

$$f_R(V,\vartheta)dV = \frac{\Theta\left[\sqrt{1 - \frac{1}{4}(V/V_{\text{sw}})^2} - |c|\right]}{\pi V_{\text{sw}} \cdot \sqrt{1 - \frac{1}{4}(V/V_{\text{sw}})^2 - c^2}} dV, \tag{B7}$$

or using the ratio $w$ of the PUI over solar wind speeds,

$$f_R(w,c) = \frac{\Theta\left(\sqrt{1 - \frac{1}{4}w^2} - |c|\right)}{\pi\sqrt{1 - \frac{1}{4}w^2 - c^2}}, \text{ with } w \equiv V/V_{\text{sw}}. \tag{B8}$$

Any ring is described by this distribution, e.g., the ring at the mean field direction $c = c_{\text{m}}$, is described by

$$f_R(w,c_{\text{m}}) = \frac{\Theta\left(\sqrt{1 - \frac{1}{4}w^2} - |c_{\text{m}}|\right)}{\pi\sqrt{1 - \frac{1}{4}w^2 - {c_{\text{m}}}^2}}. \tag{B9}$$

The speed boundaries change accordingly to keep the value in the square root nonnegative, i.e., $1 - \frac{1}{4}w^2 - {c_{\text{m}}}^2 \ge 0$ or $|c_{\text{m}}| \le \sqrt{1 - \frac{1}{4}w^2}$; this holds, except for the case, where the mean field is parallel to the flow, i.e., $c_{\text{m}} \sim 1$, thus $w \sim 0$. Nonetheless, the superposition of rings allows for nonzero speeds even when the mean field is exactly parallel to the flow.

Next, we derive the expression of each of the PUI velocity components as functions of the gyrophase, $\phi$. Then, the respective distributions (Table 1) follow from a procedure similar to the above.

We have already derived $u_z(\phi)$. For the full description of the PUI velocity we need to derive the components

$$u_{\binom{x}{y}}(\phi) = \vec{u}(\phi) \cdot \begin{pmatrix} \hat{x} \\ \hat{y} \end{pmatrix} = u_{\parallel} \cdot \begin{pmatrix} \hat{B} \cdot \hat{x} \\ \hat{B} \cdot \hat{y} \end{pmatrix} + u_{\perp} \cdot \left[ \cos\phi \begin{pmatrix} \hat{e}_x \cdot \hat{x} \\ \hat{e}_x \cdot \hat{y} \end{pmatrix} + \sin\phi \begin{pmatrix} \hat{e}_y \cdot \hat{x} \\ \hat{e}_y \cdot \hat{y} \end{pmatrix} \right], \tag{B10}$$

Then, we use

$$\hat{B} \cdot \hat{x} = \sin\vartheta\cos\varphi, \ \hat{e}_x \cdot \hat{x} = -\cos\vartheta\cos\varphi, \ \hat{e}_y \cdot \hat{x} = -\sin\varphi, \text{ and} \tag{B11a}$$

$$\hat{B} \cdot \hat{y} = \sin\vartheta\sin\varphi, \ \hat{e}_x \cdot \hat{y} = -\cos\vartheta\sin\varphi, \text{ and } \hat{e}_y \cdot \hat{y} = \cos\varphi, \tag{B11b}$$

where and $u_{\perp} = V_{\text{sw}} \sin\vartheta$, $u_{\parallel} = -V_{\text{sw}} \cos\vartheta$, and find

$$u_{\binom{x}{y}}(\phi) / V_{\text{sw}} = -\sin\vartheta \cdot \left[ (1 + \cos\phi)\cos\vartheta \begin{pmatrix} \cos\varphi \\ \sin\varphi \end{pmatrix} + \sin\phi \begin{pmatrix} \sin\varphi \\ -\cos\varphi \end{pmatrix} \right]. \tag{B12}$$

## Appendix C. Pitch-angle scuttering of a non-delta function, with nonconstant diffusion coefficient

In the case of an arbitrary nonconstant diffusion coefficient, the coefficients drop dramatically with increasing $n$. Specifically, we show that $|A_n| \le const. \cdot n^{-2}$ for any $n \ge 1$. The proof is below.

By integrating by parts, we have

$$A_n = \int_{-1}^{1} f(c,0)\phi_n(c)\ dc = -\lambda_n^{-1} \cdot \int_{-1}^{1} f(c,0)\left[\partial_c \left(D_{cc}\partial_c\right)\right]\phi_n(c)\ dc = \lambda_n^{-1} \cdot \int_{-1}^{1} D_{cc} f'(c,0)\phi_n'(c)\ dc \tag{C1}$$

Thus,

$$A_n = \lambda_n^{-1} \cdot \int_{-1}^{1} D_{cc} f'(c,0)\, d\phi_n(c) = -\lambda_n^{-1} \cdot \int_{-1}^{1} \phi_n(c)[D_{cc} f'(c,0)]' dc . \tag{C2}$$

Applying the Cauchy–Schwarz inequality, we have

$$|A_n| \le \lambda_n^{-1} \cdot \left(\int_{-1}^{1} \left|[D_{cc} f'(c,0)]'\right|^2 dc\right)^{\frac{1}{2}} \cdot \left(\int_{-1}^{1} \left|\phi_n(c)\right|^2 dc\right)^{\frac{1}{2}} = \lambda_n^{-1} \cdot const. . \tag{C3}$$

where $\int_{-1}^{1} \left|\phi_n(c)\right|^2 dc = 1$, because the eigenfunctions are normalized, while the $n$-independent constant is $const. \equiv \sqrt{\int_{-1}^{1} \left|[D_{cc} f'(c,0)]'\right|^2 dc}$. Therefore, $|A_n| \le \lambda_n^{-1} \cdot const.$. Then, we find the Rayleigh quotient (R.A. Horn & C.R. Johnson 2012):

$$\lambda_n = \frac{\int_{-1}^{1} D_{cc} \left|\phi_n'(c)\right|^2 dc}{\int_{-1}^{1} \phi_n(c)^2\ dc} = \int_{-1}^{1} D_{cc} \left|\phi_n'(c)\right|^2 dc . \tag{C4}$$

The $n$-th eigenfunction $\phi_n(c)$ has exactly $n$ interior zeros on $-1 \le c \le 1$, meaning $\phi_n'(c)$ changes sign $n$ times in this interval. Thus, the typical distance between zeros of $\phi_n(c)$ is on average ~$2/n$. Obviously, this is not true for the $n=0$ case. The change of $\phi_n(c)$ between two sequential zeros is finite, and independent of n. Therefore, $|\phi_n'(c)|$ grows inversely proportional to the half distance between zeros, i.e., $|\phi_n'(c)| \propto n$.

Therefore, from the Rayleigh quotient, we obtain that $\lambda_n \propto n^2$, and the coefficients scale as $|A_n| \le const.' \cdot n^{-2}$ (where the finite constant value $const.'$ encloses all the $n$-independent integration constants).

## Acknowledgments

This work was funded by the IMAP mission as a part of NASA’s Solar Terrestrial Probes (STP) Program (80GSFC19C0027).

## ORCID iDs

G. Livadiotis https://orcid.org/0000-0002-7655-6019
D. J. McComas https://orcid.org/0000-0001-6160-1158